# Skuld: a prokaryotic gene caller that weighs evidence from the genome, protein profiles and a protein language model

Lauren Michelle Lui[1,†] and Torben Noerup Nielsen[2,†]

[1] Environmental Genomics and Systems Biology Division, Lawrence Berkeley National Laboratory, Berkeley, CA

[2] Jorgmundir, Tacoma, WA

[†] These authors contributed equally to this work.

## Abstract

We present Skuld, an open-source prokaryotic gene caller and extensible framework that combines evidence about genes in one probabilistic model. Skuld weighs the genome’s coding and start statistics, with evidence from known proteins (protein profiles and a protein language model), against a threshold calibrated for each genome on simulated intergenic DNA. On 611 complete genomes of species not used in development, Skuld is better than Prodigal and GeneMarkS-2, the two most popular prokaryotic genome gene callers, on four main measures: (1) conserved genes missed, (2) short conserved genes missed, (3) long false calls on reversed DNA and (4) false calls in shuffled-intergenic islands. Skuld misses 792 of 1,322,717 conserved genes, against 2,339 for GeneMarkS-2 and 2,692 for Prodigal, and 1,880 of 57,565 short conserved genes, against 3,489 and 3,657. It makes 2.3 false calls per Mb of shuffled intergenic DNA, against 21.2 and 194.9, and misses 14 of 33,641 annotated ribosomal-protein genes, against 703 and 694. Among genes with experimentally determined N-termini, Skuld chooses 427 wrong starts and Prodigal 644 on the 9,995 both call; Skuld 423 and GeneMarkS-2 588 on the 9,864 both call. In 184 public complete Patescibacteriota genomes, Skuld calls ribosomal-protein genes that GeneMarkS-2 and Prodigal miss in most genomes.

## Introduction

Nearly everything learned from a prokaryotic genome comes from gene calls. A missed gene looks like a missing function, a wrong start changes a protein’s N-terminus, and a false call adds a protein that does not exist. Long-read sequencing now frequently yields complete genomes from metagenomes, often as single circular contigs (Shaw et al. 2026). Some belong to lineages far from most cultured organisms, such as the Patescibacteriota, whose ribosomes and genes depart from those of textbook bacteria (Brown et al. 2015). For such genomes there is no curated annotation to fall back on: the gene calls are the annotation.

Prokaryotic gene calling is not a solved problem. GeneMarkS, Glimmer3 and Prodigal agreed on both ends of only about 70% of the genes of 45 replicons (Tripp et al. 2015). The starts that Prodigal and GeneMarkS-2 predict differ from NCBI’s annotation for 7–22% of a genome’s genes on average, more in GC-rich genomes (Gemayel et al. 2021). Among 15 tools compared on six genomes, none was best on every genome, and on five genomes the ab initio tools missed about a quarter of the annotated genes shorter than 300 nt (Dimonaco et al. 2022). Of 350 conserved genes that GeneMarkS-2, Prodigal and Glimmer3 all missed, 39 were ribosomal-protein genes, 17 of them bL36 (Lomsadze et al. 2018; protein names as in Ban et al. 2014). The errors are concentrated in short genes, genes of atypical composition, GC-rich genomes, and genes translated without a Shine–Dalgarno (SD) site.

For more than a decade two programs have carried most of this work. Prodigal (Hyatt et al. 2010) underlies much of the annotation made outside NCBI: the Joint Genome Institute adopted it for its submissions and reannotations (Hyatt et al. 2010; Tripp et al. 2015). Three of the four annotation pipelines in a recent benchmark of 156,033 genomes (Jundzill et al. 2026) call genes with Prodigal or with Pyrodigal, its Python bindings (Larralde 2022): Prokka (Seemann 2014), Bakta (Schwengers et al. 2021), and eggNOG-mapper (Cantalapiedra et al. 2021). The fourth, NCBI’s PGAP, uses GeneMarkS-2+. Such pipelines add annotation, not a new gene model. Prodigal’s last release, 2.6.3, dates from February 2016. The GeneMark family (Borodovsky and McIninch 1993; Lukashin and Borodovsky 1998; Besemer et al. 2001) underlies NCBI’s annotation, through GeneMarkS+ (Tatusova et al. 2016) and, since November 2018, GeneMarkS-2+ (Li et al. 2021), NCBI’s form of GeneMarkS-2 (Lomsadze et al. 2018).

Skuld treats a gene call as a decision on evidence: whether an open reading frame (ORF) holds a gene, and where the gene starts. The evidence enters one probabilistic model as terms on one scale, so that each piece can be weighed against the rest, and Skuld reports the posterior probability of each gene and of its start (Fig. 1). Most of the evidence comes from the genome. GeneMark-type three-periodic Markov chains trained on the genome score an ORF against intergenic DNA and against its other five frames (Lukashin and Borodovsky 1998; Lomsadze et al. 2018), and models learned from the genome score each start: the ribosome-binding motif, the sequence around the start and, where present, the promoter boxes of leaderless transcripts. How much evidence a gene needs is set for each genome by calling a decoy, random sequence modeled on its own intergenic DNA, so a genome whose non-coding DNA looks coding gets a stricter threshold. Evidence from known proteins is also a term of the score. Hits of profile HMMs add a fixed amount. A protein language model answers a different question, whether the ORF’s amino-acid sequence looks like a protein at all, and adds a graded amount. Either way, Skuld still chooses each gene’s start and how it fits among its neighbors. New kinds of evidence can enter Skuld as further terms. Its core reimplements Prodigal’s (Hyatt et al. 2010; Methods): it builds on Prodigal’s training on the genome and its score of each start, and chooses a genome’s genes together by dynamic programming over all candidate genes.

Skuld is open source. It is as simple as Prodigal for standard use, and offers documented options for experts. By default, it takes evidence from a protein language model, pLM-109Mf; an option turns it off. We test its gene calls on 611 complete genomes of species not used in its development, and its starts against experimental evidence in 73 genomes. It misses fewer conserved genes than Prodigal and GeneMarkS-2, short ones included, and makes fewer false calls in DNA that should hold no genes; on genes with experimentally determined N-termini it chooses fewer wrong starts than either. Even without its language model, Skuld is better than both on each of these, and the language model’s evidence improves its calls further. We then turn to the 184 public complete Patescibacteriota genomes: how many of their detected ribosomal-protein genes the callers miss.

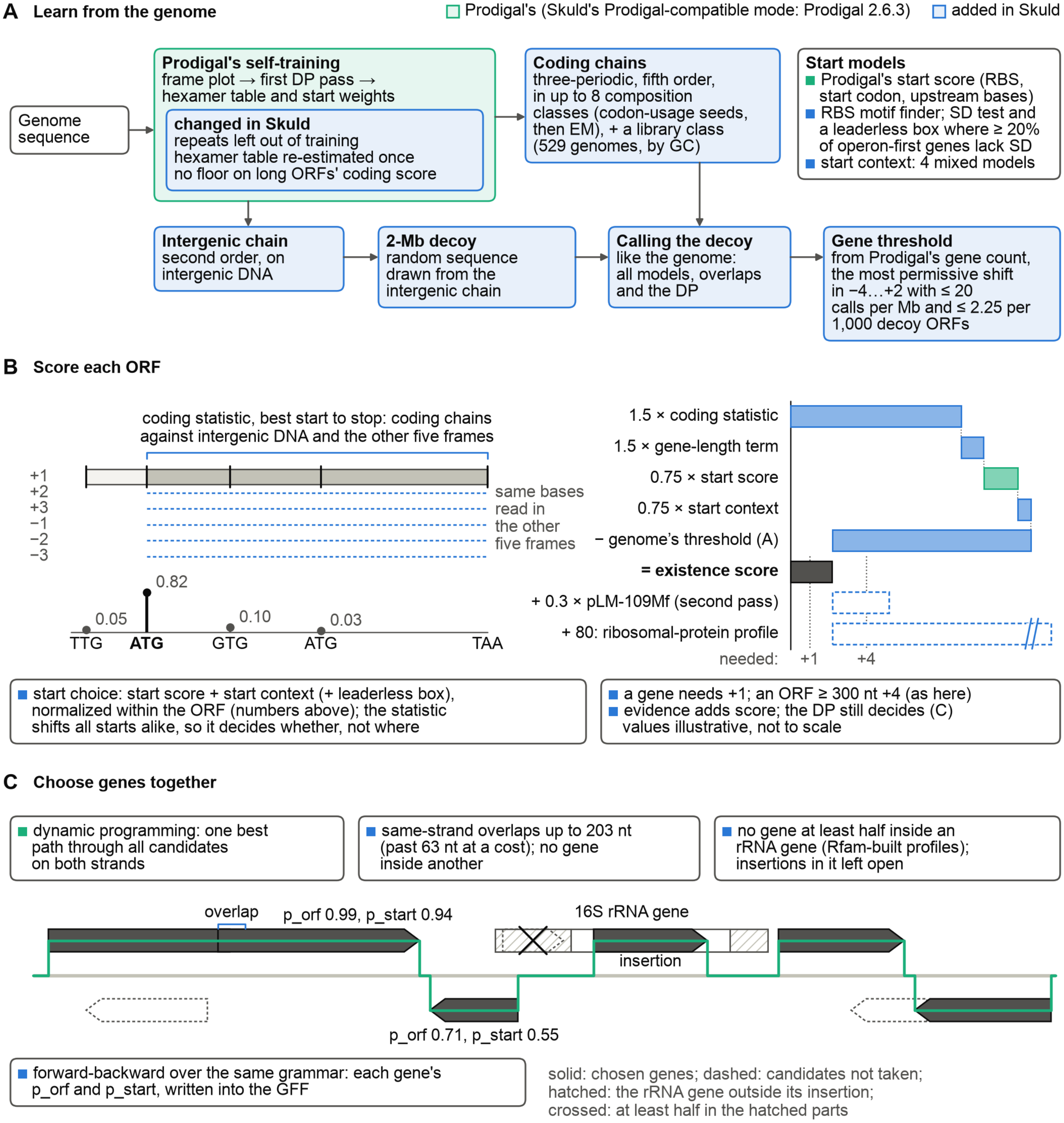

**Figure 1.** How Skuld calls genes. (*A*) Training on the genome: Prodigal’s self-training with repeats left out; coding chains in composition classes and an intergenic chain; start models (motif or SD model, start context, and a leaderless promoter box where needed); and the per-genome threshold, calibrated by calling a 2-Mb decoy drawn from the intergenic chain. (*B*) Scoring an ORF: the existence score decides whether it holds a gene (coding statistic against intergenic DNA and the other five frames, gene-length term, start terms of the best start, the genome’s threshold, 80 score units if a ribosomal-protein profile passes, and evidence from a protein language model, pLM-109Mf, in a second pass); Prodigal’s score of each start and the start terms decide its start. (*C*) Gene selection by Prodigal-type dynamic programming

over all start and stop codons, with no gene at least half inside a detected rRNA gene, except in its insertions, and output with the posterior probabilities of each gene and of its start.

## Results

### The test set and the four main measures

The test set holds 611 complete RefSeq genomes (Supplemental Table S1), 554 bacteria and 57 archaea from 42 phyla, with GC contents from 22% to 76% (112 genomes below 35%). It holds one genome per bacterial genus and per archaeal species, none closer than 95% average nucleotide identity (ANI) to any genome used in development.

The four main measures are (1) conserved genes missed, (2) short conserved genes missed, (3) long false calls on reversed DNA and (4) false calls in shuffled-intergenic islands. The first two count missed genes, the last two false calls on decoys (DNA made from each genome that should hold no genes). The main reference set is caller agnostic: it holds every ORF of at least 30 codons whose protein has homologs among the six-frame translations of test genomes from at least two other phyla, except ORFs conserved for reasons other than coding (Methods). It holds 1,322,717 conserved reference genes in the 611 genomes. Only 25,931 are shorter than 300 nt, so a second set holds 57,565 short conserved genes: annotated genes shorter than 300 nt with a homolog in another phylum, leaving out those whose coordinates rest on GeneMarkS-2+’s ab initio prediction alone. A caller calls a reference gene when it calls its stop codon.

Each caller trained itself on the real genome with its standard settings (Methods) and called the decoys with that model. The reversed decoy, each record reversed but not complemented, keeps composition and codon periodicity and tests long false calls (300 nt and longer). The shuffled-intergenic islands test false calls in intergenic-like DNA: the genome’s intergenic segments, each shuffled keeping its dinucleotide counts, in 10-kb islands inserted between genes about every 20 kb.

We also consider the genes missed in two more reference sets, the annotated genes with a homolog in another phylum and the annotated ribosomal-protein genes (Table 1A); several kinds of calls on the real genomes (Table 1B); and calls on five more decoys (Methods).

### Skuld is better than Prodigal and GeneMarkS-2 on all four measures

Against Prodigal, Skuld was better on all four main measures, and resampling by phylum agreed on each (Fig. 2; Supplemental Fig. S1; Methods). It missed 792 conserved reference genes against 2,692, and 1,880 short conserved genes against 3,657; on reversed DNA it made 26.5 long calls per Mb against 182.8, and in shuffled-intergenic islands 2.3 calls per Mb against 194.9.

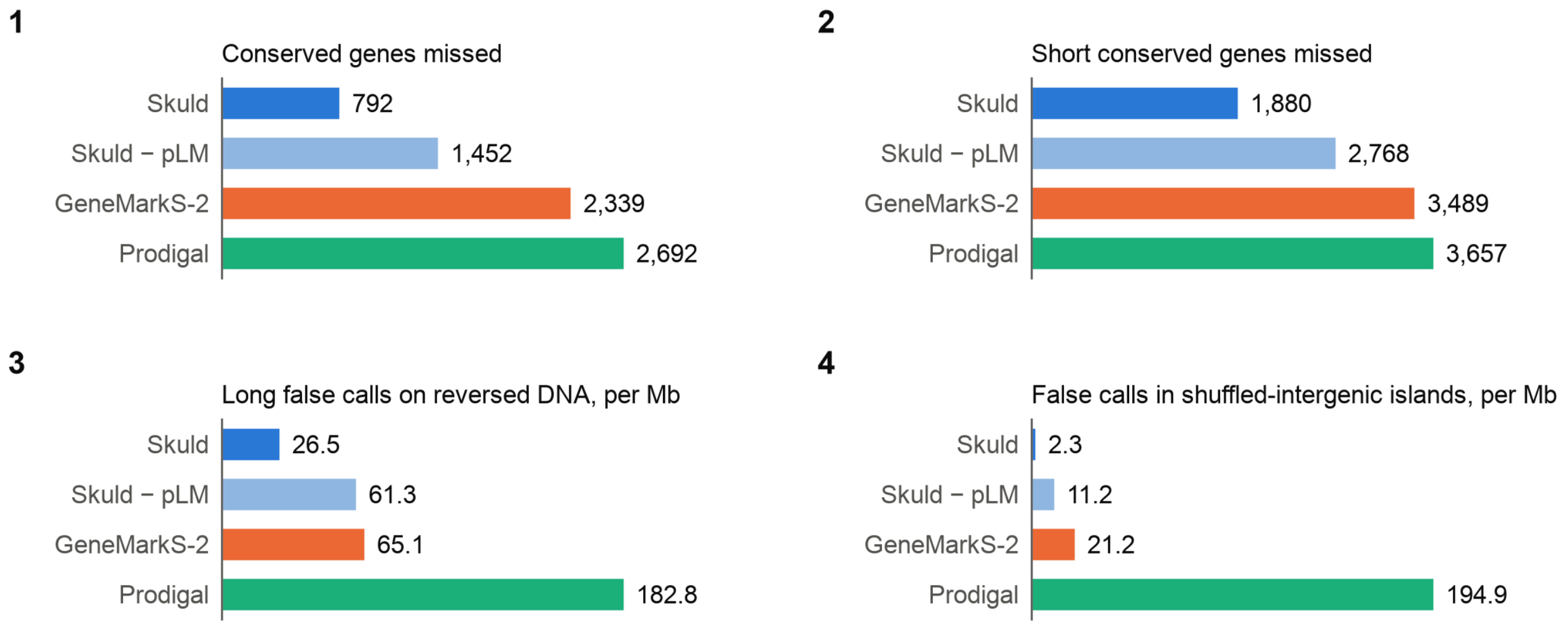

**Figure 2.** The four main measures on the test set (611 genomes), as totals over all genomes: (1) conserved reference genes missed, (2) short conserved genes missed, (3) calls of 300 nt and longer per Mb of reversed DNA and (4) calls per Mb of shuffled-intergenic islands. Skuld: the default, with evidence from our protein language model; Skuld − pLM: Skuld without it. Supplemental Fig. S1 gives the intervals.

Against GeneMarkS-2, Skuld was better on all four main measures. It missed 1,547 fewer conserved reference genes (792 against 2,339) and 1,609 fewer short conserved genes (1,880 against 3,489). It made fewer calls in shuffled-intergenic islands (2.3 against 21.2 per Mb) and fewer long calls on reversed DNA (26.5 against 65.1 per Mb). Resampling by phylum agreed on each.

Short genes make up 2% of the main reference set but most of the difference (Table 1A): of the reference genes shorter than 300 nt, Skuld missed 164 and GeneMarkS-2 1,164; of the longer ones, 628 and 1,175. Leaving out ribosomal-protein genes, which Skuld’s profile evidence finds, Skuld still missed fewer short genes than GeneMarkS-2: 164 against 747 in the main reference set and 1,875 against 2,889 short conserved genes.

The lead is broad: against GeneMarkS-2, Skuld missed fewer conserved reference genes in 460 genomes and more in 31, made fewer island calls in 596 and more in 7, and made fewer long calls on reversed DNA in 604 and more in 7. In the 112 genomes below 35% GC, Skuld missed 131 fewer conserved reference genes and 142 fewer short conserved genes, and made fewer long calls on reversed DNA (14.0 against 42.4 per Mb).

Missing fewer genes could come from making more calls, but Skuld made the fewest (Table 1B). On real DNA it made the fewest of two kinds of calls that are almost always false: calls the annotation lacks that lie mostly antisense to a conserved reference gene, and calls whose protein matches AntiFam’s profiles of spurious proteins (Eberhardt et al. 2012). No decoy measures a third kind: calls between genes that the annotation lacks and no other phylum shares, most shorter than 300 nt. Skuld made more of these than GeneMarkS-2 (14,017 against 10,085). Of the 4,298 of these that only Skuld made, 25.4% match a protein from another genus in UniRef90 (The UniProt Consortium 2025). Among ORFs of the same genomes and lengths that no caller chose, 4.8% do. The share is 13.5% and 12.8% for the calls that only GeneMarkS-2 or only Prodigal made, and 27.7% for the calls all three made (Supplemental Methods; Supplemental Table S3).

**Table 1A.** Genes missed on the test set (611 genomes), by reference set (genes in the set)

| Reference set | Skuld | GeneMarkS-2 | Prodigal |
|---|---:|---:|---:|
| Main reference set, shorter than 300 nt (25,931) | 164 | 1,164 | 990 |
| Main reference set, 300 nt and longer (1,296,786) | 628 | 1,175 | 1,702 |
| Annotated genes with a homolog in another phylum (1,617,733) | 4,463 | 5,571 | 7,863 |
| Annotated ribosomal-protein genes (33,641) | 14 | 703 | 694 |

**Table 1B.** Calls made on the test set (611 genomes)

| Calls | Skuld | GeneMarkS-2 | Prodigal |
|---|---:|---:|---:|
| All calls | 2,123,328 | 2,133,408 | 2,140,473 |
| Not annotated, mostly antisense to a conserved reference gene | 305 | 677 | 1,024 |
| Matching AntiFam’s profiles of spurious proteins | 271 | 434 | 1,253 |
| Inside annotated structural RNA genes | 142 | 1,124 | 1,800 |
| Between genes, not annotated, no homolog in another phylum | 14,017 | 10,085 | 24,346 |

### Fewer missed ribosomal-protein genes and fewer calls in RNA genes

Some of the other measures showed larger differences. Of 33,641 annotated ribosomal-protein genes in the 611 genomes, Skuld missed 14, GeneMarkS-2 703 and Prodigal 694 (Fig. 3A; Supplemental Fig. S2); Skuld missed fewer than GeneMarkS-2 in 389 genomes and more in none. The most often missed was bL36: GeneMarkS-2 missed 250 and Prodigal 190 of its 608 annotated genes, Skuld none. We developed Skuld’s profile evidence on this measure, in part after a test run (Supplemental Methods). The profiles add evidence that a gene is there; they do not make the call.

Skuld also made fewer calls inside annotated structural RNA genes, a false-call measure on real DNA: 142, against 1,124 for GeneMarkS-2 and 1,800 for Prodigal (Table 1B). On the five other decoys (Methods) it made 93% to 99% fewer calls than GeneMarkS-2.

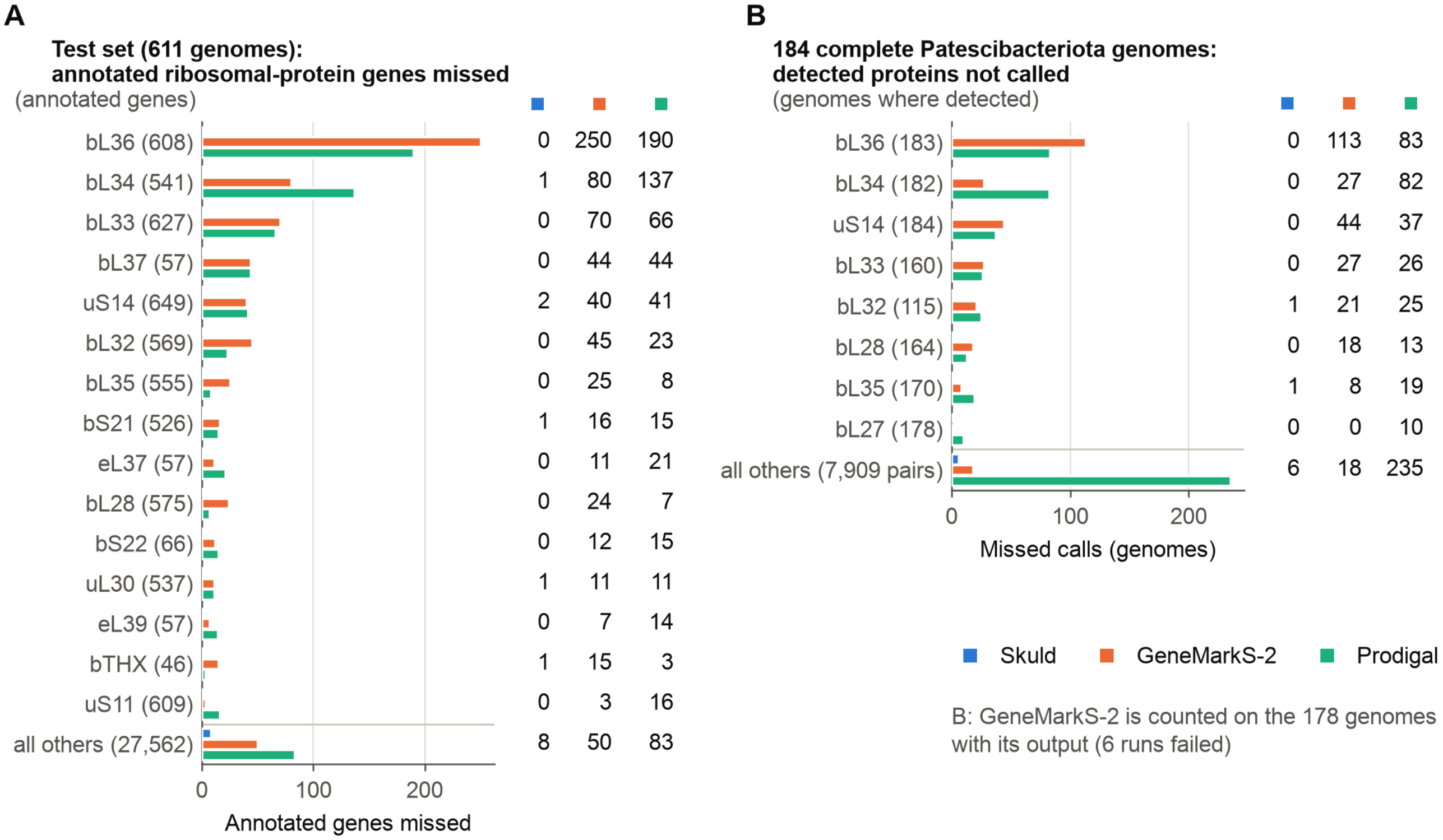

**Figure 3.** Ribosomal-protein genes missed, by protein (names as in Ban et al. 2014 or, for bS22 and bL37, as annotated). (*A*) Test set (611 genomes): annotated genes missed by each caller, for the 15 proteins missed most often (annotated genes in parentheses) and the rest; in all, Skuld missed 14, GeneMarkS-2 703 and Prodigal 694 of 33,641 genes. (*B*) 184 public complete Patescibacteriota genomes: missed calls, genome-protein pairs detected by Pfam or KOfam profiles but not called (genomes with the protein detected in parentheses); in all, Skuld 8, GeneMarkS-2 276 (of the 178 genomes it completed) and Prodigal 530, 270 of them in the 12 genomes that use genetic code 25. Skuld’s profile evidence uses the same Pfam families, so its counts in *B* are low partly by construction.

### Fewer wrong starts where experimental evidence exists

We tested starts on the 73 genomes with experimental start evidence (Supplemental Table S2). All were used in Skuld’s development, and many in that of Prodigal and GeneMarkS-2 (Hyatt et al. 2010; Lomsadze et al. 2018); Skuld fits its start models to each genome’s own sequence. The start measure uses one kind of evidence, starts confirmed by sequencing the protein’s N-terminus, in 69 genomes. On the 9,995 such genes whose stop Skuld and Prodigal both call, Skuld chose a wrong start for 427 and Prodigal for 644; on the 9,864 that Skuld and GeneMarkS-2 both call (no GeneMarkS-2 output for *Aeropyrum pernix*), Skuld chose 423 and GeneMarkS-2 588. Skuld was better than both (Fig. 4; Supplemental Fig. S3), with 165 fewer wrong starts than GeneMarkS-2. Against GeneMarkS-2 it had fewer wrong starts in 30 genomes, more in 8 and as many in 30; five genomes account for 116 of the 165.

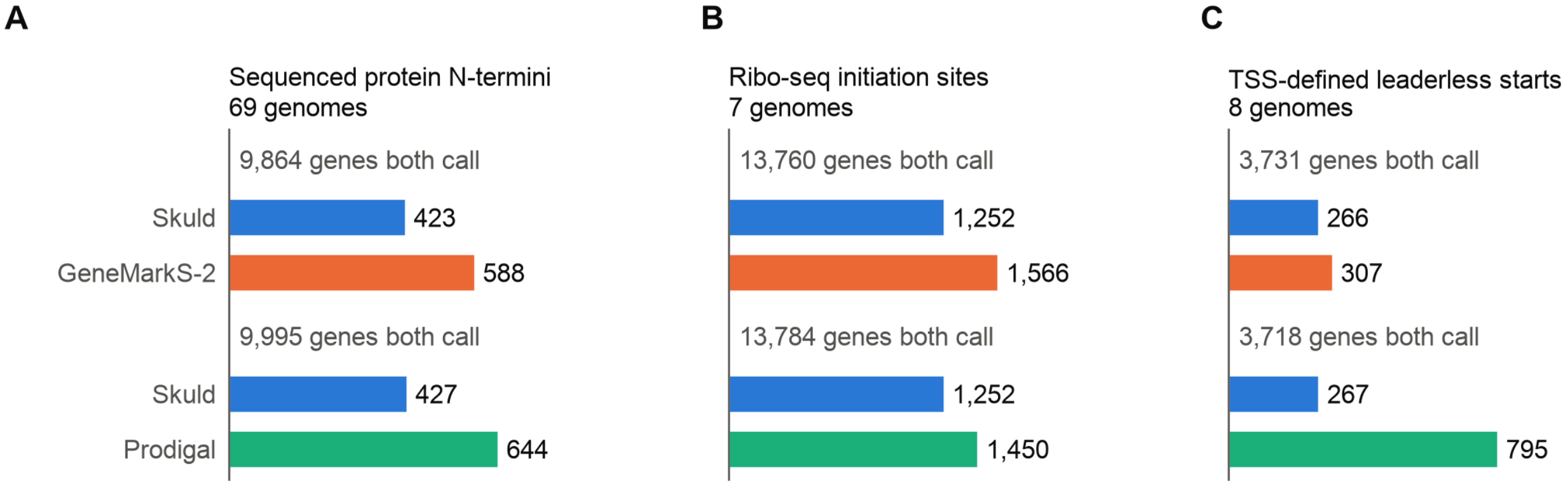

**Figure 4.** Wrong starts on genes with experimental start evidence, counted on the genes both callers of a pair call with a start codon inside the sequence, Skuld against GeneMarkS-2 and against Prodigal: (*A*) sequenced protein N-termini, the start measure (69 genomes; 68 for GeneMarkS-2), (*B*) ribosome-profiling (Ribo-seq) initiation sites (7 genomes) and (*C*) leaderless starts from transcription start sites (TSS; 8 genomes). Counts are rounded; a gene in several evidence sets counts as the mean of its verdicts. Supplemental Fig. S3 gives the rates and the paired differences with their intervals.

The two other kinds, each with fewer than 10 genomes, point the same way. On initiation sites from ribosome profiling in 7 genomes, Skuld chose 1,252 wrong starts on 13,760 genes and GeneMarkS-2 1,566, more than Skuld in every genome; Prodigal chose 1,450 on 13,784. On leaderless starts defined by transcription start sites in 8 genomes, Skuld chose 266 wrong starts on 3,731 genes and GeneMarkS-2 307; Prodigal, which has no model of leaderless initiation (Hyatt et al. 2010), chose 795 on 3,718.

### Evidence from a protein language model

In recent years, protein language models (pLMs) have been used to study and better understand the general structure of proteins. We trained multiple such models with a simple BERT scheme (Devlin et al. 2019) on a subset of UniRef100 (Methods). By default, Skuld uses pLM-109Mf, one of them (109 million parameters) trained further on small proteins: in a second pass, its scores for each candidate ORF are evidence of whether the ORF codes. This evidence improved all four main measures (Fig. 2; Supplemental Note S1). The model’s evidence bears on whether an ORF codes, not on where it starts: the start results were the same with or without it. The option `--pLM none` turns the model off; without it, Skuld needs no GPU, so many genomes at once can be called on ordinary processors.

Without a language model (Skuld − pLM), Skuld was also better than GeneMarkS-2 on all four measures, and resampling by phylum agreed; it made 61.3 long calls per Mb of reversed DNA, against 65.1 for GeneMarkS-2 and 26.5 for Skuld. Of the 1,617,733 annotated genes with a homolog in another phylum, Skuld missed 1,108 fewer than GeneMarkS-2 (4,463 against 5,571) and Skuld − pLM 301 fewer. Skuld − pLM missed 17 ribosomal-protein genes and made 200 calls in RNA genes; Skuld missed 14 and made 142.

### Profile evidence lets Skuld call ribosomal-protein genes that standard callers miss

Ribosomal-protein genes are nearly universal and among the single-copy genes commonly used to judge completeness (Brown et al. 2015), so a caller that misses them makes a complete genome look incomplete. A profile search can show that such a gene is there, but a profile hit is not a gene call: it marks a stretch of protein in one frame, without a start. Skuld takes the hit as evidence, and its own model chooses the start and resolves overlaps, so that the hit becomes a gene call (Methods). Neither Prodigal nor GeneMarkS-2 can take profiles as evidence. In the 184 public complete Patescibacteriota genomes we searched every ORF in all six frames with Pfam and KOfam profiles of 58 ribosomal proteins (Methods). Per genome, 44 to 53 of 58 proteins were detected (median 50), 9,245 of 10,672 genome-protein pairs in all. A detected pair without a call is a missed call.

GeneMarkS-2 had missed calls in 124 of the 178 genomes it completed, Prodigal in 146 of 184 and Skuld in 6 (Fig. 3B). In all, GeneMarkS-2 had 276 missed calls (284 genes; a protein can have several detected genes in a genome), Prodigal 530 (540 genes) and Skuld 8 (14 genes). Prodigal had 270 of its missed calls in the 12 Gracilibacteria genomes that use genetic code 25, in which TGA codes for glycine: Skuld and GeneMarkS-2 read through TGA there, but Prodigal used its default code 11. In the 178 genomes all three completed, Skuld called 161 detected genes that both GeneMarkS-2 and Prodigal missed; 10 were missed by all three.

The missed genes could have been called. Nearly all are intact: 269 of the 284 genes GeneMarkS-2 missed, and 514 of Prodigal’s 540, have an ATG, GTG or TTG start that keeps at least 80% of the Pfam alignment. Most are genes of short ribosomal proteins: GeneMarkS-2 missed bL36 in 113 of the 177 genomes in which it was detected and Prodigal in 83 of 183, and the next most often missed were bL34, uS14 and bL33 for both. Skuld’s own misses are of another kind: 8 of its 14 missed genes are pieces of seven genes broken in two, and such a gene cannot be called whole. Six of the seven are broken by a frameshift, all in genomes assembled from Nanopore reads, and one by a stop codon inside the gene (Supplemental Note S7). Of the other six, two were detected only by KOfam, whose profiles Skuld does not use, three have no acceptable start, and only one, a bL35 gene, was missed although Skuld’s evidence reached it. In the two control genomes, Skuld missed none, GeneMarkS-2 three (among them bL36 of *Escherichia coli* K-12) and Prodigal one.

Skuld’s count is low partly by construction, because its evidence uses the same Pfam families as the detection: it shows that the evidence becomes calls, not that Skuld would find these genes without it. The test set gives an independent check, because its ribosomal-protein genes come from the annotation, not from profiles: without its profile evidence, Skuld − pLM would miss 525 of the 33,641 annotated ribosomal-protein genes, and with it 17, against 703 for GeneMarkS-2 and 694 for Prodigal (Supplemental Methods).

Detection itself is only a lower bound on presence (Fig. 6). Neither profile set detected uL30 in any genome, as Brown et al. (2015) reported for the Patescibacteriota with a similar Pfam search; bS21 was not detected in 104 genomes, uL1 in 40 (all of them among the 46 Minisyncoccia) and bL9 in 98. The two profile sets disagree for several proteins (uL29: Pfam 164 genomes, KOfam 9), and a protein that neither detects may simply be too diverged.

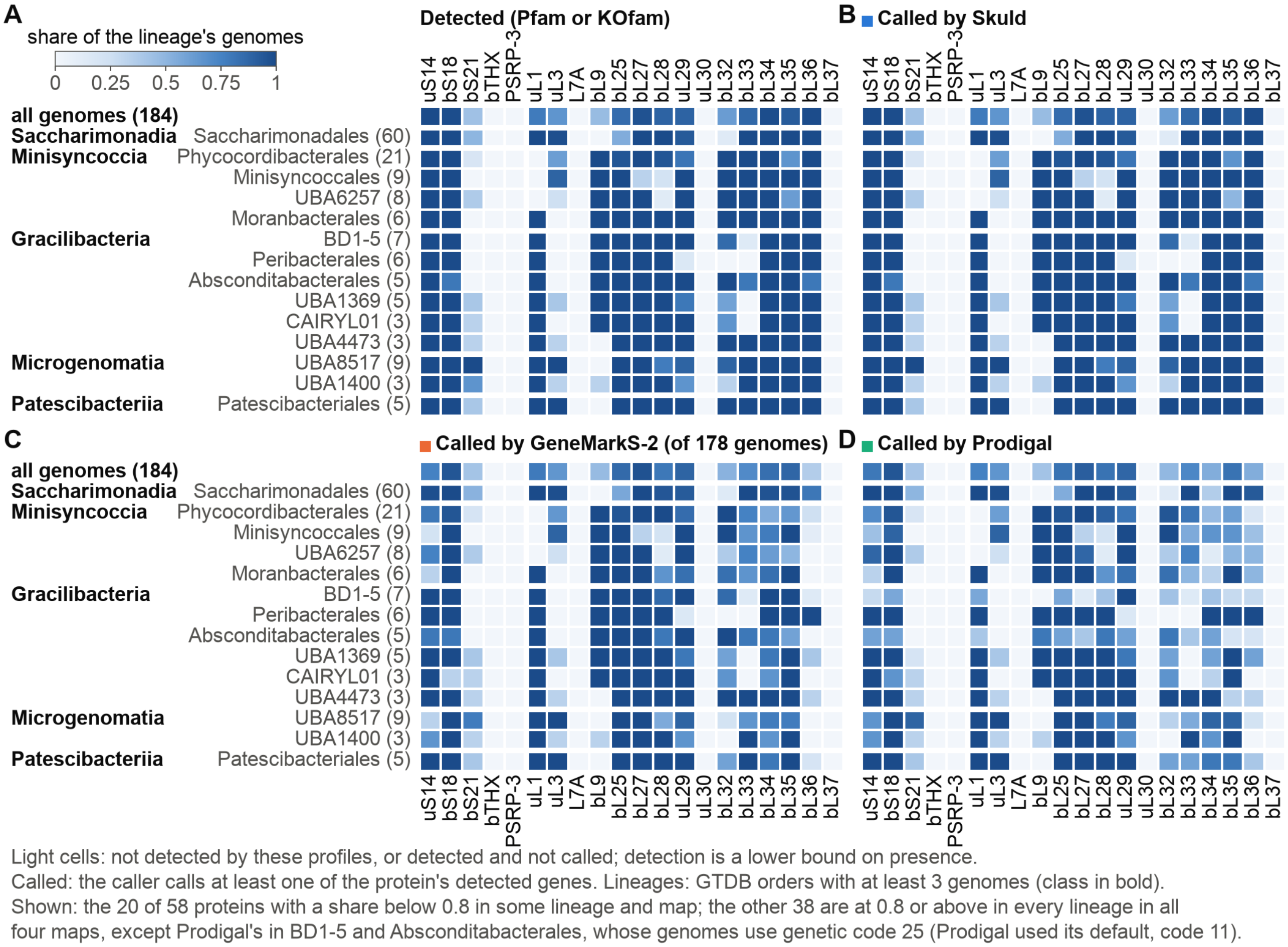

**Figure 6.** Ribosomal proteins detected and called in 184 public complete Patescibacteriota genomes. Rows: all genomes, then the 14 orders of the Genome Taxonomy Database (GTDB) R232 with at least three genomes (150 genomes; smaller orders count only in the first row). Blue scale: the share of genomes in which the protein is (*A*) detected by Pfam or KOfam profiles, or detected and called by (*B*) Skuld, (*C*) GeneMarkS-2 (of the 178 genomes it completed) and (*D*) Prodigal 2.6.3; called means that at least one detected gene is called. Light cells: not detected by these profiles, or detected and not called. Columns: the 20 of 58 proteins whose share is below 0.8 in some row and panel (names as in Fig. 3; PSRP-3 and L7A as their profiles name them); the other 38 are at 0.8 or above in every row shown, except in Prodigal’s rows for BD1-5 and Absconditabacterales, whose genomes use genetic code 25 (Prodigal used its default, code 11).

## Discussion

Prodigal and GeneMarkS-2 both chose a wrong start for about 6% of the genes whose N-termini have been sequenced. On the test set, each missed about 700 annotated ribosomal-protein genes (Fig. 3A), and in most of the public complete Patescibacteriota genomes they missed detected ones. These are not obscure genes: they are among the most conserved genes a cell has, and nearly all of those missed in Patescibacteriota genomes are intact. Short genes fare worst: the two callers missed about 0.2% of the conserved genes on the test set but about 6% of the short ones, and Skuld 3.3%. Our analysis of Skuld’s own misses points to the cause: a self-trained caller learns what a gene looks like from the genome’s typical genes, and short genes with unusual composition and weak start signals fall below its threshold (Supplemental Note S5).

On the test set, the other two callers also missed 439 of the 792 conserved genes Skuld missed; Supplemental Note S5 analyzes the misses of Skuld − pLM.

We built the test so that its result could be checked rather than taken on trust: the main reference set comes from no caller’s output, and the test set is large and new at the species level. The test also has limits. Development used the same measures, on other genomes. We changed Skuld after the first run, and three of the changes, the higher threshold for long ORFs, three ribosomal-protein profiles and the number of composition classes, were prompted by test runs (Supplemental Methods). The 73 genomes with start evidence were used in development, by us and by the authors of the other callers. Measures built on the RefSeq annotation favor GeneMarkS-2. Decoy counts compare callers and are not false-discovery rates: shuffled sequence is easier to reject than realistic non-coding sequence (Caballero et al. 2014), and reversed sequence keeps approximate palindromes that inflate false matches (Glidden-Handgis and Wheeler 2024). We have not tested Skuld on phage or viral genomes. The next work lies in the short calls that no decoy measures and in genes the profiles do not yet cover.

The Patescibacteriota genomes show what a caller must not assume. Some lineages use SD in every genome and others in none, and the anti-SD sequence does not determine SD use (Supplemental Note S6); *E. coli* ribosomes find the correct starts even without SD pairing (Saito et al. 2020). Start models therefore have to be learned for each genome, as Skuld’s are.

Because Skuld’s evidence enters as terms of one model, new evidence needs a calibrated score and a weight, not a new way of deciding. Both kinds of evidence from known proteins helped: the language model’s evidence improved all four main measures, and profile evidence cut the annotated ribosomal-protein genes missed by Skuld − pLM from 525 to 17. A profile hit is not a gene: it marks a stretch of protein in one frame. Skuld takes the hit as evidence and lets its own model choose the start and the overlaps, so that the hit becomes a properly delimited gene. User-supplied profile HMMs can enter the same way, as the language model’s scores do. Clade-specific profile sets could cover genes that standard methods miss in a lineage, such as the diverged ribosomal proteins of the Patescibacteriota, and a better language model could recover genes the present one argues against: its evidence cost Skuld 113 of the 164 genes that only Skuld misses (Supplemental Note S5). New evidence need not come from proteins. Skuld already uses one signal of transcription, the promoter box of leaderless genes; whole promoters and terminators would mark where transcripts begin and end, and so where a ribosome can land.

## Methods

### Skuld’s model

**Overview.** We built Skuld to combine the strengths of current gene callers with new kinds of evidence. We started from Prodigal: from its paper (Hyatt et al. 2010) and a prose specification of Prodigal 2.6.3’s behavior (Supplemental File S1), we reimplemented its core in Rust (Matsakis and Klock 2014). In Prodigal mode, which runs this core alone, Skuld’s output is identical to Prodigal 2.6.3’s, byte for byte, wherever Prodigal’s behavior is defined (Supplemental Methods). This gave us confidence that we had Prodigal’s core right before we changed it. We then changed Prodigal’s model and added ideas from GeneMarkS-2, taken from its publications rather than its code (Lomsadze et al. 2018): a GeneMark-type coding statistic, a gene-length term, models for genes of atypical composition and a model of leaderless transcription (below). To these, Skuld adds composition classes, a gene threshold set for each genome from decoy DNA, and two kinds of evidence from known proteins: hits to protein profiles and scores from a protein language model (below). Fig. 1 outlines Skuld’s model, and the Supplemental Methods (“Skuld’s model”) give its parameters. Skuld uses no annotation of the genome it calls.

As in Prodigal, a candidate gene runs from an ATG, GTG or TTG start codon to the next in-frame stop codon and is at least 90 nt long (stop codon included), and dynamic programming chooses the set of candidate genes with the highest total score. Unlike Prodigal, Skuld also takes candidates of 60 to 89 nt when profile evidence supports them (below). An ORF is the stretch between two in-frame stop codons; its candidate genes share its stop and differ in their start. Skuld adds all its scores on one scale, in score units: each kind of evidence, from the genome or from known proteins, is a term of the same sum. Rules, not terms, set the shortest gene and the longest overlap and keep genes out of rRNA genes (below). To turn the scores into probabilities, it weights each possible set of genes by $\exp(0.3 \times \text{its total score})$ (forward–backward algorithm): one unit more multiplies a gene’s odds by about 1.35, and we call a gene likely when its posterior probability is above 0.5. By default, Skuld makes two passes: the first calls genes from the DNA sequence and the profile hits, the protein language model pLM-109Mf scores the protein of each ORF to which the first pass gives a posterior probability of at least 0.01, and the second pass calls genes with that evidence added (Language-model evidence, below). We call the first pass alone Skuld − pLM.

**Training.** Skuld trains itself on the genome as Prodigal does (Hyatt et al. 2010), with five changes. Prodigal’s coding model is a table of hexamer frequencies in a first set of genes, relative to the whole genome. Skuld leaves tandem repeats out of that first table, and it leaves later copies of long repeats, such as rRNA operons, out of all training, so that repeated sequence counts about once. It estimates the table again from all candidate genes, each weighted by its posterior probability. It drops Prodigal’s minimum coding score for long ORFs, which lets long non-coding ORFs score as coding. And it mixes in a generic table for the ORF’s GC content, so that genes of unusual composition can still score as coding; the generic tables come from a built-in library of 529 complete genomes, one per genus (Supplemental Methods). Skuld also trains the coding chains of its existence score (Gene existence, below).

**Start choice.** Within an ORF, Skuld ranks the starts by Prodigal’s score of each start: the coding score from that start to the stop plus the start score, which covers the start codon, the ribosome-binding site and the sequence upstream (Hyatt et al. 2010). Skuld scores the ribosome-binding site with motifs it learns from the genome. Only genomes with signs of leaderless transcription keep Prodigal’s test, which chooses between such motifs and Shine–Dalgarno motifs (Supplemental Methods). Two more models learned from the genome shift this ranking: a start-context model of the sequence around the start and, in most genomes with signs of leaderless transcription, a leaderless model — a promoter box that competes with the ribosome-binding site, as in GeneMarkS-2 (Lomsadze et al. 2018). Both leave the ORF’s highest score as it was; they change only which start ranks highest. The start ranked highest is the ORF’s best start.

**Gene existence.** Each ORF has an existence score, which decides whether the ORF holds a gene; the start choice (above) ranks its candidate genes. The main term of the existence score is a GeneMark-type coding statistic (Lukashin and Borodovsky 1998; Lomsadze et al. 2018). Skuld trains coding chains — three-periodic fifth-order Markov chains — on its candidate genes, each weighted by its posterior probability. It trains them in up to eight composition classes, seeded by the codon usage of likely genes, so that genes of different codon usage each have a model. A library class — coding chains from the 529 library genomes — joins them; its score is lowered for ORFs shorter than 300 nt, because among such ORFs in AT-rich genomes it supported more false calls than genes. A second-order chain, the intergenic chain, models the DNA between genes, each position weighted by its probability of lying outside every gene. For each class, the statistic is the log-odds of the ORF’s sequence, from its best start to its stop, under the class’s coding chains in the ORF’s own frame, against a background that is half intergenic DNA and half the same chains in the other five frames. An ORF inside a real gene but in another frame therefore scores low. Skuld combines the classes’ statistics, weighting the composition classes by their shares of the genes (Supplemental Methods). At the best start, the existence score replaces Prodigal’s score: a weighted sum of the statistic, a gene-length log-odds of GeneMarkS-2’s form (Lomsadze et al. 2018) and the best start’s start and start-context scores, plus the genome’s offset (Gene threshold, below; weights in Supplemental Methods). Every other start moves by the same amount, so the existence score decides whether the ORF holds a gene, not where it starts.

**Gene threshold.** The genome’s offset sets its gene threshold: the dynamic programming keeps a gene only if its score, offset included, raises the total. Skuld first sets the offset so that the existence scores give as many likely genes as Prodigal’s scores. It then draws 2 Mb of decoy DNA from its intergenic chain and calls it as it calls the genome, but without the margins below, the profile and language-model evidence or the rRNA mask. It moves the offset to the most permissive value at which the decoy gets at most 20 calls per Mb, or fewer in genomes whose decoy has few long ORFs (Supplemental Methods). Last come the margins: an ORF must score one unit above the threshold to hold a gene, and four units if its gene from the best start is 300 nt or longer (Supplemental Methods). Earlier gene finders also set a threshold for each genome from random sequence: EasyGene from DNA drawn from a Markov chain of the genome (Larsen and Krogh 2003), and ZCURVE from shuffled ORFs (Guo et al. 2003); Skuld instead calls decoy DNA drawn from its intergenic chain and counts its own calls there.

**Profile evidence.** Skuld can use hits to profiles of protein families as evidence that an ORF holds a gene. Its built-in profiles are of ribosomal proteins, because callers miss ribosomal-protein genes, short ones above all (Results). They are 125 Pfam ribosomal-protein families (bacterial, archaeal and plastid; Pfam 38.2; Paysan-Lafosse et al. 2025) and profiles of three short proteins that Pfam lacks or covers only in part (bS22, the 32-residue form of bL37, and bTHX), which we built from RefSeq proteins (O’Leary et al. 2016). An option replaces them with other profiles in HMMER3’s format. Skuld scores every ORF of at least 60 nt, from its first start codon, against the profiles with its own implementation of HMMER3’s scoring (Eddy 2011), which is much faster than running HMMER and gives effectively the same results (Supplemental Methods). A hit counts if it reaches the family’s gathering threshold (for the three added profiles, one set on development genomes) and its alignment covers at least 60% of the profile. Such an ORF gains 80 score units at every start, loses 20 units at a start that would cut the alignment, and may hold a gene as short as 60 nt (Supplemental Methods). The dynamic programming then decides as for any ORF: a hit adds evidence; it does not force a call.

**Gene selection and output.** Prodigal’s dynamic programming chooses the genes. Skuld lets genes on the same strand overlap by up to 203 nt instead of Prodigal’s 63, at a cost, but lets no gene lie inside another (Supplemental Methods). Because ORFs in rRNA genes can look like conserved genes, Skuld calls no gene lying at least half inside an rRNA gene, except in its introns and other insertions. It finds 16S, 23S and 5S rRNA genes with profiles built from Rfam 15.1 seed alignments (Ontiveros-Palacios et al. 2025; Supplemental Methods). The GFF output gives each called gene’s posterior probability and that of its start.

**Language-model evidence.** Skuld’s default protein language model, pLM-109Mf, is pLM-109M, trained on UniRef100 proteins of bacteria, archaea and viruses, then on 5.8 million small proteins (Supplemental Methods; Supplemental Table S5); on the development genomes it missed fewer genes and made fewer false calls than pLM-109M (Supplemental Note S1). It scores the protein of every ORF with a first-pass posterior probability of at least 0.01, from the ORF’s most probable start. The evidence is how much more likely the model finds the protein than the amino-acid composition of the genome’s genes does (taken from the first pass’s calls). For each residue, we subtract the amount at which the evidence would favor neither annotated genes nor wrong-frame ORFs, set on development genomes for each range of genome GC content and ORF length (Supplemental Methods). Without this, small positive amounts summed over long non-coding ORFs would lift them over the threshold. The second pass adds 0.3 times this evidence to every start of the ORF (the weight and the way the evidence is computed were chosen on development genomes; Supplemental Note S1) and keeps the first pass’s training and threshold.

### Development and test genomes

Most of the genomes we developed Skuld on come from three sets of complete RefSeq genomes, 1,559 in all, drawn like the test set (below). We also used the 79 genomes we gathered first, most of them because experiments show where their genes start; among them are the 73 genomes on which we test starts (Start evidence, below). We fitted three of Skuld’s settings on 8 of these genomes (Supplemental Methods). For some choices, we used other genomes as well (Supplemental Methods, “Development genomes”). The four main measures, missed ribosomal-protein genes and calls in RNA genes guided development.

For the test set, we drew complete genomes from NCBI RefSeq’s assembly summaries of October 2, 2026 (O’Leary et al. 2016): the latest versions of full assemblies at the Complete Genome level, with genetic code 11, not used in development or in Skuld’s built-in libraries. We went round the 1% GC bins, taking one genome from each in turn, at most one per bacterial genus and per archaeal species; we then added one genome for each phylum not yet in the set. We downloaded each genome with NCBI Datasets (O’Leary et al. 2024) and replaced it if it had a run of more than 10 Ns, CheckM2 1.1.0 completeness below 95% or contamination above 5% (Chklovski et al. 2023), or an ANI of 95% or more (skani 0.3.2; Shaw and Yu 2023) to a development genome, a library genome or a genome already in the set. We took each replacement from the same 1% GC bin — or, for a phylum’s last genome, from that phylum where possible — and checked it the same way (Supplemental Methods). GeneMarkS-2 gave no output for 6 of the 617 genomes picked, for reasons unknown to us; the test set holds the other 611, with 2,360 Mb in 1,020 sequences.

### Reference sets and decoys

In the test genomes, the main reference set holds every ORF of at least 30 codons, from its first start codon, whose protein has homologs among the six-frame ORFs of test genomes of at least two other phyla (MMseqs2, Steinegger and Söding 2017; $E \leq 10^{-10}$, alignment over at least half of both). Of two such ORFs in different frames over the same DNA, it keeps the one with the higher bit score. It leaves out ORFs in RNA genes and pseudogenes and four kinds of artifacts: ORFs inside rRNA genes (except in insertions, which can hold genes), mostly antisense to annotated genes, at CRISPR arrays and over part of a tRNA gene (Supplemental Methods, which also define the other reference sets and the calls of Table 1).

Each genome has seven decoys: its sequences reversed, not complemented; two dinucleotide shuffles (Altschul and Erickson 1985); DNA from a fifth-order Markov chain of its annotated intergenic DNA; and three kinds of 10-kb islands, made from one shuffle, from the Markov decoy and from shuffled intergenic segments. We inserted the islands between genes of the real genome about every 20 kb, so that decoy DNA is called among real genes (Supplemental Methods). Skuld sets its gene threshold on decoy DNA of its own (above), which no measure uses.

### Callers and comparisons

Every caller trained on each real genome and called the genome and its seven decoys with the model it had trained (Table 2). All results labeled Skuld come from one binary, run with one thread per genome (Software availability).

**Table 2.** The callers and how they were run

| Caller | Version | Test set (611 genomes; each genome and seven decoys) | Genomes with start evidence (73) | Patescibacteriota (184) | Runs without output |
|---|---|---|---|---|---|
| Skuld | 0.1.0 | default settings, `--domain` bacteria or archaea; decoys called from its training file | as on the test set, `-g 11` (4 for *Mycoplasma pneumoniae*) | default settings, `--domain bacteria -g auto` | none |
| GeneMarkS-2 | gms2.pl 1.15, gmhmmp2 1.25 | genome type from the domain, `--gcode 11`, default settings, one run; decoys called with its final model | genome type from the domain, `--gcode auto`, default settings, one run | genome type bacteria, `--gcode auto`, default settings, one run | 1 of 73; 6 of 184 |
| Prodigal | 2.6.3 | single mode, defaults (Supplemental Methods) | 2.6.3 binary; `-g 11` (4 for *M. pneumoniae*) | 2.6.3 binary; single mode, defaults | none |

### Measures, claims and statistics

We compare Skuld with another caller one measure at a time, on the totals that Figure 2 shows: genes missed (measures 1 and 2) and false calls per Mb of decoy DNA (measures 3 and 4). Skuld is better on a measure when its total is lower in at least 97.5% of 2,000 resamplings of the genomes. Because related genomes are not independent, we also resampled phyla (Supplemental Methods). On the 73 genomes with start evidence and the 184 Patescibacteriota genomes, we scored each caller on the genomes for which it gave output.

### Start evidence

We tested starts on 73 genomes (52 bacteria with code 11, *Mycoplasma pneumoniae* with code 4, 20 archaea) with published evidence of three kinds, mapped onto the assemblies we used (Supplemental Table S2): starts from N-terminal protein sequencing, initiation sites from ribosome profiling (Ribo-seq) and starts of leaderless transcripts from transcription start sites. Where Ribo-seq (Meydan et al. 2019; Weaver et al. 2019) places a gene’s start at least two codons upstream of a supported start and in the same frame, translation begins there, so we set the supported start aside: the starts of 159 genes, 101 of them in one N-terminal proteomics set (*Salmonella* SL1344; Supplemental Methods). A call’s start is right if it is among the gene’s supported starts. We compared two callers on the genes both called with a start codon inside the sequence, each gene once per kind of evidence (Supplemental Methods). We base the start comparison on starts from sequenced protein N-termini, the start measure: Skuld is better than the other caller when it has fewer wrong starts in at least 97.5% of resamplings of the genomes, as for the four main measures.

### Patescibacteriota genomes and analyses

We used the 184 of the 248 public complete Patescibacteriota assemblies with CheckM2 completeness of at least 90%, contamination below 5% and a classification in GTDB R232 (Parks et al. 2026; Supplemental Methods).

For ribosomal proteins, we searched all six-frame ORFs of at least 30 codons with two profile sets covering 58 proteins: the 64 bacterial families of Skuld’s Pfam set (hmmsearch, HMMER 3.4; Eddy 2011) and 55 KOfam profiles (Aramaki et al. 2020), each at its own thresholds. In the 12 Gracilibacteria genomes in which Skuld and GeneMarkS-2 both read TGA as a sense codon, we read the ORFs with code 25 (TGA for glycine). A protein is detected if either profile set finds it; a caller misses it if it calls no gene ending at the stop of an ORF in which it was detected (Supplemental Methods). The callers ran as in Table 2, with *E. coli* K-12 MG1655 and *Bacillus subtilis* 168 as controls.

### Use of AI

This work was done with Claude (Anthropic; model Claude Opus 5.5, used through Claude Code) under the authors’ direction. The authors revised the manuscript and take full responsibility for its content.

### Software availability

Skuld’s source code is available at https://github.com/tnn111/Skuld under the GNU General Public License, version 3 or later, archived at Zenodo (DOI: TBD) with the evaluation and analysis scripts of this paper. The results come from Skuld 0.1.0 at its default settings. Skuld runs the language model itself, with pLM-109Mf’s calibration, and downloads pLM-109Mf’s weights (SHA-256 c6ec2dcb…55b2) from the v0.1.0 release on first use.

## Data access

The test genomes and the 73 genomes with start evidence are public NCBI RefSeq and GenBank assemblies (accessions in Supplemental Table S1), and the start-evidence sets come from the cited publications (Supplemental Table S2). The 184 Patescibacteriota genomes are public NCBI assemblies (accessions in Supplemental Table S1). Supplemental Tables S1 and S2 and Supplemental File S1 are archived at Zenodo with Skuld’s source code (DOI: TBD).

## Competing interest statement

The authors declare no competing interests.

## Acknowledgments

Author contributions: L.M.L. and T.N.N. contributed equally. This work received no outside funding.

# Supplemental Material

*Skuld: a prokaryotic gene caller that weighs evidence from the genome, protein profiles and a protein language model*

## Contents

# Supplemental Methods

**Skuld: a prokaryotic gene caller that weighs evidence from the genome, protein profiles and a protein language model**

Lauren Michelle Lui and Torben Noerup Nielsen

## Skuld’s model

**Candidate genes, scores and posterior probabilities.** As in Prodigal, a candidate gene runs from an ATG, GTG or TTG start codon to the next in-frame stop codon and is at least 90 nt long, stop codon included (60 nt with profile evidence, below). Scores are in score units, which the dynamic programming adds up. The posterior probabilities come from the forward–backward algorithm over the same candidate genes and overlap costs, each possible set of genes weighted by $\exp(\tau \times \text{its total score})$ with $\tau = 0.3$, so that one score unit multiplies a gene’s odds by $e^{0.3} \approx 1.35$. They leave out two of the dynamic programming’s overlap rules and its last step, which removes some genes from the best set, so they can differ from the calls. Likely genes are those with a posterior probability above 0.5. The GFF output gives each called gene’s posterior probability and that of its start.

**Training.** Skuld trains itself on the genome as Prodigal does (Hyatt et al. 2010), with the five differences below; Prodigal’s training has none of them.

- **Tandem repeats.** Prodigal’s coding model is a table of hexamer log ratios: how often each hexamer occurs in a first set of genes, against how often it occurs in the whole genome (both strands). Skuld leaves a codon out of this first table if it lies in a tandem repeat: a 30-residue window of the translated gene in which, for one period $p$ of 1 to 12 residues, at least half of the residues are the same as the residue $p$ positions further on.

- **One re-estimation.** Skuld then estimates the hexamer table once more, from all candidate genes, each weighted by its posterior probability of being a gene under Skuld’s model; Prodigal estimates it once, from that first set of genes.

- **Repeated sequence.** Prodigal trains on every copy of repeated sequence; in Skuld, sequence present in several copies, such as rRNA operons, insertion sequences and duplicated genes, enters training about once. Skuld leaves a stretch of at least 200 nt out of all training if every one of its bases lies in a 32-nt word that also occurs earlier in the genome, on either strand; the first copy of a repeat therefore stays. Copies need not be identical: where a later copy differs from every earlier copy, the differing bases stay in training and split the later copy into pieces; pieces shorter than 200 nt stay as well, and Skuld leaves longer ones out.

- **No minimum coding score for long ORFs.** Prodigal keeps the coding score of long ORFs positive (Hyatt et al. 2010). Its coding score of an ORF is a hexamer score plus a term for the ORF’s length, and for an ORF whose length term exceeds 3 it raises the hexamer score to at least half of the length term. Skuld drops this minimum.

- **Library of coding models.** Skuld also scores each ORF with a generic coding model for the ORF’s own GC content, taken from a built-in library made from 529 complete genomes. These are RefSeq reference genomes (421 bacteria, 108 archaea), drawn at random across GC content: at most 8 bacteria and 3 archaea per 1% GC bin, and at most one per genus. The ORF’s hexamer score (the coding score before its length term) mixes the two models:

$$\ln((1 - \pi) \exp(n) + \pi \exp(a)),$$

where $n$ and $a$ are its scores under the genome’s own model and under the library’s model, and $\pi = 0.1$ is the prior probability that a gene follows the library’s model. Genes whose composition differs from that of the genome’s typical genes, such as horizontally transferred genes, can then still score as coding. Prodigal uses the genome’s own model alone; GeneMarkS-2 takes the better of its typical and atypical models instead of mixing them (Lomsadze et al. 2018).

**Start choice.**

- **Ranking of starts.** Within an ORF, Skuld ranks the starts by Prodigal’s score of each start: the coding score from that start to the stop plus the start score (start codon, RBS and upstream sequence; Hyatt et al. 2010). Skuld halves Prodigal’s extra penalty on a start that leaves out upstream sequence that scores as coding. The two models below enter this ranking normalized within the ORF: each start gets its model score minus the best one among the ORF’s starts (the start-context score with weight 1.5), and the ORF’s highest total is kept as it was. The start ranked highest is the ORF’s best start. The posterior scale ($\tau = 0.3$, above), the context weight and the halved penalty were fitted on 8 of the 73 genomes with start evidence (main text).
- **Start-context model.** It mixes four position-specific models of the sequence around a start, from 40 nt upstream to 17 nt downstream of it, each scored against the composition of all candidate starts at the same positions. It is trained by EM on the starts of candidate genes, each weighted by its posterior probability, with a prior toward the genome’s start context as a whole.
- **Ribosome-binding site (RBS).** Prodigal decides for each genome, by its Shine–Dalgarno (SD) test, whether to score the RBS with SD motifs or with a motif finder that learns the genome’s own upstream motifs (Hyatt et al. 2010). Skuld always uses the motif finder, except in a genome in which at least 20% of the called starts of likely first genes of operons (genes with no gene on the same strand within 100 nt upstream) have a negative SD score. Such a genome keeps Prodigal’s SD test.
- **Leaderless transcription.** A genome that keeps the SD test usually also gets a model of leaderless transcription, as GeneMarkS-2 has (Lomsadze et al. 2018). In Skuld this model is a 6-nt promoter box upstream of the start, scored as an alternative to the RBS. Skuld learns the box’s motif and the distribution of its spacer (the distance from the box to the start codon) from the genome: in bacteria the −10 box, starting from TAnnnT, with spacers of 3–14 nt; in archaea a box starting from TTTAnn, with spacers of 18–29 nt.

**Gene existence.** At an ORF’s best start, the existence score replaces Prodigal’s score (main text):

$$1.5\,(s + f(L)) + 0.75\,P + 0.75\,C + o,$$

where $s$ is the coding statistic, $f(L)$ the gene-length term, $P$ Prodigal’s start score and $C$ the start-context score of the best start, and $o$ the genome’s offset (Gene threshold, below). Every other start of the ORF moves by the same amount, so the existence score decides whether the ORF is a gene, not which start it uses. Its parts:

- **Coding statistic.** For each class $c$ (composition classes and library class, below), $L_c(f)$ is the log-odds of the ORF’s sequence, from its best start to its last sense codon, under the class’s coding chains read in frame $f$, against the intergenic chain: $f = 0$ is the ORF’s own frame, $f = 1$ and 2 the shifted frames on its strand and $f = 3–5$ the frames on the other strand. The coding chains are three-periodic Markov chains of order 5, interpolated toward lower orders; the intergenic chain is of order 2, trained on the genome with each position weighted by its probability of lying outside every gene, from the posterior probabilities of training. The class’s statistic is $L_c(0) - \ln(1/2 + (1/10) \Sigma_{f=1–5} \exp L_c(f))$: the ORF’s own frame against a background that is intergenic DNA with probability 1/2 and each of the other five frames with 1/10. The ORF’s statistic is $s = \ln \Sigma_c \pi_c \exp s_c$ over the classes, where $s_c$ is the class’s statistic, the library class has $\pi = 0.1$ and the composition classes share the other 0.9 in proportion to their genes.

- **Gene-length term.** Skuld adds a log-odds that an ORF of $L$ nt is a gene rather than non-coding DNA, of the form GeneMarkS-2 uses: gamma-distributed gene lengths against exponentially distributed lengths of non-coding stretches (Lomsadze et al. 2018). Its scale for gene lengths is 750 nt, which we chose on development genomes (300 nt in GeneMark; Lukashin and Borodovsky 1998), and for non-coding stretches 150 nt, as there:

  $$f(L) = 2 \ln(L/240) - (L - 240)/750 + (L - 240)/150.$$

  The term is 0 at 240 nt, negative for shorter ORFs and rises with length. Skuld caps it at 0.77, its value at 300 nt, so that length counts against short ORFs but gives no further credit beyond 300 nt.

- **Composition classes.** Skuld clusters the genome’s likely genes (posterior gene probability above 0.5, at least 240 nt) by their codon frequencies, with k-means on standardized frequencies, started from equal groups along the first principal component. It makes eight groups, or one per ten such genes when there are fewer than 80. It trains one class of coding chains on each group and refines the classes by EM. A subset of genes in nearly every prokaryotic genome, 5–33% of them, shares the codon usage of the highly expressed ribosomal-protein genes (Supek et al. 2010), so one class for these genes was the expected gain. On the development genomes, however, conserved reference genes missed leveled off at about ten classes, while decoy calls kept falling and short unannotated calls in intergenic DNA kept rising up to the 24 classes tried: more classes describe the genome’s genes more finely rather than setting highly expressed genes apart.

- **Library class.** Besides the composition classes of coding Markov chains trained on the genome (main text), the coding statistic has a library class: chains made from the same 529 library genomes, grouped by GC content and scored against a non-coding background of the same GC. The library class can explain an ORF of any length. In AT-rich genomes, however, it explained false calls more often than genes among ORFs shorter than 300 nt. Skuld therefore holds this class back below 300 nt: its score gains $4 \times (f(L) - f(300))$, a negative amount, for ORFs shorter than 300 nt, and nothing for longer ones.

**Gene threshold.** The genome’s offset $o$ (above) is set in training, in three steps; the margins come at calling.

- **Matched count.** First, $o$ is set so that the existence scores give as many likely genes as Prodigal’s own scores.
- **Decoy.** Skuld draws 2 Mb of DNA from the intergenic chain (fixed seed, after 1,000 bases discarded) and scores and calls it as it does the genome: the same scores, start models, overlap rules and dynamic programming, without the margins, the profile and language-model evidence and the rRNA mask, which come later.
- **Search.** It calls the decoy at offsets from 4 units below to 2 units above the matched one and keeps the highest at which the decoy gets at most 20 calls per Mb and at most 2.25 calls per 1,000 of its stop-to-stop ORFs (both strands) of 150 nt or longer, found by bisection to 1/64 unit; if even 4 units below give more calls, it keeps that offset. The second limit holds genomes whose non-coding DNA has few long ORFs, such as AT-rich genomes, to as few false calls per ORF as the others. Because Prodigal-type dynamic programming reports only one connected chain of genes on a gene-poor sequence (Decoy islands, below), Skuld counts the decoy’s calls on that chain and on the best chains to its left.
- **Margins.** At calling, every ORF must score one unit above the threshold, and an ORF whose gene from its best start is 300 nt or longer three units more, four in all (Supplemental Note S3).

**Profile evidence.** An ORF that passes a profile — a built-in ribosomal-protein profile or one given with the option — gains 80 score units on the coding score of every start (main text). The details are as follows.

- **Scorer and prefilter.** Skuld scores the profiles itself rather than running HMMER because that is much faster, with effectively the same results. On 20 development genomes (81 Mb), its profile scan took 6.2 s of the gene model’s 125 s of run time, while hmmsearch (HMMER 3.4) needed 100 s of CPU time for the same proteins and profiles. We wrote the scorer from HMMER3’s published method (Eddy 2011), without HMMER’s code. It reads profiles in HMMER3’s format, so profiles given with the option go through the same scorer. Skuld scores an ORF against a profile only if a fast prefilter, built like BLAST’s, finds a seed: two 3-residue words that each score at least 7 bits at some profile position, on one alignment diagonal (the same offset between profile positions and residues) within 40 residues of each other, and an ungapped segment on that diagonal that scores at least 20 bits. On 61 development and public Patescibacteriota genomes, Skuld’s scorer with this prefilter passed 2,975 of the 3,141 ORFs that hmmsearch passed, and 9 ORFs that hmmsearch did not pass. Half of the ORFs that only hmmsearch passed fail Skuld’s requirement that an alignment cover 60% of the profile. Where both scored an ORF with the same profile, the scores agreed closely: the median difference was 0.00 bits, and 90% of the differences lay between −0.8 and +3.0 bits (4,175 ORFs).
- **The three added profiles.** We built the profiles for bS22, bL37 and bTHX from RefSeq proteins whose names and lengths match the protein (bS22 28–40 residues, bL37 29–40, bTHX 34–46), leaving out these families’ proteins in the test genomes of the time; the bL37 of *Roseimaritima multifibrata*, a genome added to the test set later, is one of the 178 bL37 training proteins (Supplemental Note S4). We clustered the proteins at 90% identity (bTHX 80%) with MMseqs2 (Steinegger and Söding 2017), aligned them with MAFFT L-INS-i (Katoh and Standley 2013) and built profiles with hmmbuild: bS22 from 30 sequences, bL37 from 85 and bTHX from 403.

- **Thresholds of the added profiles.** We set each threshold 2 bits above the highest score the profile reached, with an alignment over at least 60% of the profile, among 29.6 million ORFs that are not annotated genes, in 121 development genomes and their decoys. The thresholds are 18.1 bits for bS22, 21.2 for bL37 and 23.3 for bTHX. For bL37, two ORFs in real genomes scored higher; we took them to be bL37 genes missing from the annotation and left them out.
- **Starts.** A start loses 20 score units if it would leave out more than a fifth of the aligned residues. A second rule applies in an ORF that Skuld would not call without the profile evidence (its best start scores 0 or less without the 80 units) and whose alignment reaches the beginning of the profile (one of its first three positions). There, a start also loses these 20 units if it lies more than 12 residues upstream or more than 3 residues downstream of the residue that the profile’s first position would align to. A start loses the 20 units only once, even where both rules apply.

**rRNA genes.** Skuld calls no gene that lies at least half inside an rRNA gene (main text). It finds the rRNA genes as follows.

- **Profiles.** HMMER3 nucleotide profiles built from the Rfam 15.1 seed alignments (Ontiveros-Palacios et al. 2025) of RF00177 and RF01959 (16S rRNA of bacteria and of archaea), RF02541 and RF02540 (23S rRNA of bacteria and of archaea) and RF00001 (5S rRNA).
- **Search.** Skuld looks up every 14-nt word that scores at least 18 bits at some profile position in the sequence, on both strands. It links word hits that lie in the same order as in the profile into chains, and a chain that covers at least a fifth of the profile is an rRNA gene. A 5S rRNA gene needs only a chain of two word hits but must start within 1,000 nt after a 23S rRNA gene.
- **Insertions.** Where two consecutive word hits of a chain are more than 150 nt farther apart in the sequence than in the profile, the stretch between them is an insertion (such as an intron or a spacer). The mask leaves insertions open, so Skuld can call genes inside them.
- **Check.** On 79 development genomes, the search found 277 of 279 annotated 16S rRNA genes, 278 of 279 23S and 249 of 300 5S rRNA genes, and nothing outside a real rRNA gene.

**Gene selection.** Prodigal lets two genes on the same strand overlap by at most 63 nt. Skuld allows same-strand overlaps of up to 203 nt, but an overlap of more than 63 nt costs 10 score units plus 0.05 units for every nucleotide beyond 63. No gene may lie inside another.

**Language-model evidence.** A protein language model, by default pLM-109Mf (main text), gives evidence that an ORF codes, which Skuld uses in a second pass over the genome; the fit in step 6 is made for each model. Skuld uses no annotation of the genome it calls; only the calibration in step 6 uses annotated genes, of development genomes.

1. **Candidate ORFs.** Every ORF to which Skuld’s first pass gives a posterior gene probability of at least 0.01, from its most probable start, translated with the genome’s genetic code, with the first codon read as methionine.
2. **The model’s score.** The model reads the protein, framed by the start and end tokens of a real protein, in one forward pass with no residue masked. At each residue it gives a probability $p$ of the residue it sees. Because training showed a chosen residue unchanged 10% of the time and replaced it by a random amino acid another 10% (Masking, below), $p$ overstates what the context alone predicts, so we use $p^* = 0.025\,p / (0.525 - 0.5\,p)$, the probability that the context alone gives the residue under that scheme. The score is the sum of $\log p^*$ over the residues after the first. ORFs longer than 510 residues are scored in 510-residue windows that overlap by about half, each residue once, in the window where it lies farthest from a cut end.

3. **Background.** The genome’s non-coding translations: the amino-acid frequencies of its translations in all six frames, after removing the codons of Skuld’s own calls in their reading frame.
4. **Two log-likelihood ratios per ORF, both against this background.** The model’s ratio uses the model’s score. The composition ratio uses the amino-acid frequencies of Skuld’s called proteins, and so measures what amino-acid composition alone says about the ORF.
5. **Per-residue value.** $x$ is the model’s ratio minus the composition ratio, divided by the number of scored residues $n$: the evidence beyond amino-acid composition, per residue.
6. **Break-even value.** $x_0$ is the value of $x$ that favors neither a gene nor a wrong-frame ORF. It comes from a logistic regression that separates annotated genes from ORFs read in a wrong frame by $x$, in 80 development genomes, fitted for each combination of genome-GC band (below 40%, 40–60%, 60% and above; on the test set, from NCBI’s GC content of the genome) and ORF length bin (below 60, 60–99, 100–199, 200–399, and 400 or more residues). At $x_0$ the fitted odds of a gene equal the ratio of genes to wrong-frame ORFs in the fitted data (its prior odds).
7. **Evidence.** $(x - x_0)n$, capped at ±9,999 score units, added with weight 0.3 to the coding score of each of the ORF’s starts.
8. **Second pass.** Skuld calls the genome again from the training file of its first pass, with the evidence. On the test set, we called each decoy the same way, with evidence for its own candidate ORFs computed with the real genome’s background and GC band.

We chose the form of the evidence and its weight among six candidates on 80 development genomes by a rule and confirmed the choice on 120 more development genomes. The rule takes the form with the largest drop in missed set A genes (below) among those that:

- do not increase the long false calls (calls of 300 nt or more on the reversed decoy) overall, in genomes of 60% GC and more, or in archaea;
- make at least 40% fewer false calls in the shuffled-intergenic islands than Skuld without a language model;
- increase the calls in RNA genes by at most 5;
- increase the missed ribosomal-protein genes by at most 2.

## The protein language models

We trained six protein language models of one design that differ only in depth (Supplemental Table S5). By default, Skuld uses the deepest, pLM-109M, trained further on small proteins: pLM-109Mf (below). Supplemental Note S1 describes how its evidence was chosen and tested.

**Training data.** We started from UniRef100 release 2026_03 (The UniProt Consortium 2025), 221,143,266 sequences, and removed the entries that contain X, B, Z or J (1,104,299), fragments (names containing “fragment”; 8,421,388), entries whose name ends in “partial” (2,365), and entries of eukaryotes or without a known domain (73,786,688). The remaining 137,828,526 proteins of bacteria (134,741,155), archaea (2,426,562) and viruses (660,809), their domain taken from the entry’s taxon in NCBI Taxonomy, hold 48.9 billion residues. We held out 31,164 of them (below) and trained on the other 137,797,362, without clustering, removing duplicates or weighting beyond UniRef100’s own merging of identical sequences. A protein longer than 510 residues (17% of the proteins, 37% of the residues) is shown as a random 510-residue window, a new one each time it is drawn.

**Masking.** As in BERT (Devlin et al. 2019), we chose 15% of the residue positions at random; a chosen residue was replaced by the mask token 80% of the time, by one of the 20 standard amino acids drawn at random (which can be the residue itself) 10% of the time, and left as it was 10% of the time. The loss is the cross-entropy at the chosen positions.

**Held-out check.** The held-out proteins are a random sample of the same data, not separated from the training proteins by sequence identity. We scored the models on 8,192 of them, each as one window with fixed chosen positions (15%), all shown as the mask token: 380,980 positions. pLM-109M predicts 56.7% of these residues (a cross-entropy of 1.373 nats per residue).

**pLM-109Mf.** Skuld’s default model is pLM-109M trained further on small proteins. We took the small proteins of the Global Microbial smORFs Catalog (GMSC; Duan et al. 2024) that have no match to AntiFam’s profiles of spurious proteins and no sign of being a fragment at a contig end, whose family has an RNAcode P value below $10^{-4}$ (Washietl et al. 2011), and that have evidence of translation: ribosome-profiling reads in at least two samples, or metaproteomic peptides covering at least half of the protein. Of these we kept those whose family (90% amino-acid identity) has members in at least two genera: 775,327 proteins. We added the small proteins of sORFdb (Hahnfeld et al. 2025), bacterial proteins of at most 100 residues, except those it holds only from SmProt and those with a nonstandard residue: 5,052,739. Without duplicates and without proteins identical to held-out proteins, these are 5,804,188 proteins with 455.4 million residues. We clustered them into families (MMseqs2; 30% identity over 80% of both) and held out 2% of the families. We mixed the rest with a random sample of training proteins that have another training protein at 30% identity or more over 80% of both, with as many residues (1,235,487 proteins). Starting from pLM-109M’s weights with a fresh optimizer, we trained on the mix for three passes, 39,260 steps of 65,536 tokens, with the same masking; the learning rate rose to $10^{-4}$ over 1,000 steps, stayed there through the second pass and fell to zero over the third. On 8,192 held-out small proteins, pLM-109Mf’s cross-entropy is 1.547 nats per residue, against 1.691 for pLM-109M. On the 7,825 windows of the held-out check whose proteins have such a relative among the training proteins, it is 1.410, against 1.349: pLM-109Mf gained on small proteins and lost a little on the others.

**Supplemental Table S5.** The six protein language models. They differ only in depth: all have width 512, the same training data and the same masking; the name gives the parameters in millions. pLM-109Mf, Skuld’s default, is pLM-109M trained further (above).

| Model | Layers | Parameters |
| --- | ---: | ---: |
| pLM-41M | 12 | 41,223,702 |
| pLM-55M | 16 | 54,867,478 |
| pLM-69M | 20 | 68,511,254 |
| pLM-82M | 24 | 82,155,030 |
| pLM-96M | 28 | 95,798,806 |
| pLM-109M | 32 | 109,442,582 |

## Development genomes

We developed Skuld on genomes kept apart from the test set. Most come from three sets of complete RefSeq genomes (O’Leary et al. 2016), drawn from the same NCBI assembly summaries as the test set (October 2, 2026): one genome per bacterial genus, cycling through 1% GC bins, from genera not used in the earlier development genomes or in Skuld’s library. The first set holds 396 genomes (336 bacteria and 60 archaea, one per genus), the second 559 (499 bacteria, 60 archaea) and the third 604 (544 bacteria, 60 archaea); in the second and third, archaea were taken one per species, at most two per genus, and 48 genomes of the third were added to fill AT-rich GC bins with further species of genera used before. That makes 1,559 genomes; genomes that use a genetic code other than 11 were left out. The other development genomes are the 79 we gathered first, most of them because experiments show where their genes start (among them the 73 genomes on which we test starts), and, for some choices, public Patescibacteriota genomes and unpublished complete genomes from our long-read metagenomes.

The smaller development sets named in the paper are parts of these: the 80 genomes of Supplemental Note S1 come from the first set and its two sets of 60 from the second and third; the 1,163 of Supplemental Note S5 are the second and third sets, and the 546 and 593 of Supplemental Note S3 those of them for which all three callers gave output; the 604 of Supplemental Note S2 are the third set, and the 121 that set the added ribosomal-protein profiles’ thresholds come from it; the 79 of the rRNA check are the genomes gathered first; the 61 of the prefilter check are every 20th genome of the third set and every 6th public Patescibacteriota genome.

## Test set

The test set holds at most one bacterial genome per genus and at most one archaeal genome per species (genera and species as in NCBI Taxonomy), with at most two archaeal genomes per genus. We picked genomes cycling through 1% GC bins (main text), aiming at 540 bacteria and 60 archaea; each genus or species was represented by its RefSeq reference genome where it had one and otherwise by a genome drawn at random, and a phylum with candidates but no pick got one genome more. We replaced a genome that failed one of the main text’s checks (a run of Ns, CheckM2 quality, or ANI to a genome used in development, in Skuld’s libraries or already in the set). If it was the last genome of its phylum, another genome of that phylum replaced it, where the phylum had one to spare. Otherwise a genome from the same 1% GC bin replaced it or, if that bin had no genus left to use, one from the nearest bin that had one. We replaced 171 genomes: 123 because of ANI, 44 because of CheckM2 and 4 because of both. We picked the two genomes of the order Pelagibacterales (SAR11) separately from the same pool, one per genus; they passed the same checks, except the comparison with our unpublished development genomes, which had left the project by then. Two genomes later found at 98.6% and 99.0% ANI to a development genome and a library genome that the selection had not compared were replaced by the same rule.

**Prodigal mode.** On the test set, we compared every output file of Skuld’s Prodigal mode with those of the Prodigal 2.6.3 binary (x86-64 build): 7,301 of the 7,332 files were identical. The other 31, in five genomes, differ only where Prodigal reads uninitialized memory in its Shine–Dalgarno scan near a sequence end; they change one call, in one of the shuffled decoys, which no main measure uses. We used the Prodigal-mode files as Prodigal’s calls.

## Changes after the test’s first run

We changed Skuld after the test’s first run but chose no value on the test genomes. In that run, Skuld made 1.088 times as many calls of 300 nt and longer on the reversed decoy as GeneMarkS-2, and we could not rule out an excess of more than 10%, the most we allowed (The main measures with their intervals, below). We therefore raised the threshold of ORFs of 300 nt and longer by one score unit, the smallest of five values from 0 to 2 that met this limit on two sets of development genomes (Supplemental Note S3). Profile evidence of 20 units was too weak for some short ribosomal-protein genes, among them bL36, so we raised it to 40, on condition that every verdict on the test set and the start measure stayed as it was (Supplemental Note S2).

Five later changes — chosen on development genomes (to the gene-length term, the library class, the threshold’s decoy, the long-ORF margin and genes in rRNA genes) — met the same condition, but with them Skuld missed more bS22, bL37 and bTHX genes; with the three added profiles, a second test run also met the condition (Supplemental Note S4). A test run with 24 composition classes, instead of three, made more short unannotated calls between genes. Skuld now uses eight classes and, since more classes make the threshold stricter for short genes of small genomes, 80 units of profile evidence; we chose both on development genomes and on unpublished complete genomes from our long-read metagenomes.

## Reference sets and decoys

The counts below are for the 611 genomes of the test set.

**Conserved reference set** (the main reference set, measure 1). No gene caller and no annotation decided which ORFs were candidates; we used the annotation only to remove ORFs in RNA genes, in pseudogenes and in four classes of artifacts. We built the set in five steps.

1. **Candidates.** Every ORF of at least 30 codons in its longest form, that is, from the first ATG, GTG or TTG after the previous in-frame stop codon.
2. **RNA genes and pseudogenes.** We left out ORFs that lie half or more inside a pseudogene or a structural RNA gene, except in rRNA genes longer than normal, whose insertions can hold genes (step 5).
3. **Conservation.** The ORF’s protein has homologs among the stop-to-stop ORFs, in all six frames, of test genomes from at least two other phyla (MMseqs2; $E \leq 10^{-10}$, with the alignment covering at least half of both proteins).
4. **One gene per locus.** Of two such ORFs that overlap by more than half of the shorter one (another reading frame of the same stretch of DNA), we kept only the one with the higher bit score.
5. **Cleaning.** We removed four classes of artifacts:
   - ORFs inside rRNA (1,440): in an rRNA gene of normal length or, in a longer one, outside its insertions. cmalign (Infernal 1.1.5; Nawrocki and Eddy 2013) finds the insertions by aligning the gene to Rfam’s model of its kind (runs of at least 50 nt; Ontiveros-Palacios et al. 2025).
   - ORFs that do not end at an annotated stop and lie mostly antisense to annotated genes (5,100).
   - ORFs touching CRISPR repeats (257) or other annotated sequence features (16).
   - ORFs that do not end at an annotated stop and overlap part of a tRNA gene (57).

The set holds 1,322,717 genes. Three Bradymonadales genomes have no phylum in NCBI Taxonomy; they take the one GTDB R232 places them in, under its NCBI name, Myxococcota (Supplemental Table S1).

**Short conserved genes** (measure 2). Few short proteins pass the conserved reference set’s strict rule: only 25,931 of its genes are shorter than 300 nt. This second set therefore uses a looser rule. It holds the annotated genes shorter than 300 nt whose protein has a homolog among the ORFs of at least one genome of another phylum ($E \leq 10^{-5}$), except genes whose annotated coordinates come from GeneMarkS-2+’s ab initio prediction alone (including them would favor GeneMarkS-2): 57,565 genes.

**Ribosomal-protein genes.** Complete annotated genes whose product the annotation names a ribosomal protein, not an enzyme or another protein associated with ribosomes: 33,641 genes.

**Calls in RNA genes.** A call counts as a call in an RNA gene if it lies at least half inside rRNA (as in step 5 above: an rRNA gene of normal length, or a longer one outside its insertions), a tRNA gene of at most 150 nt or another non-coding RNA gene, unless it ends at the stop of an annotated protein-coding gene.

**Annotated conserved genes.** Annotated genes of at least 30 codons whose protein has a homolog among the ORFs of at least one genome of another phylum ($E \leq 10^{-5}$): 1,617,733 genes.

**Set A** (the reference of the language model’s selection rule above). The conserved reference set’s homology rule, applied without the cleaning step to every ORF whose stop the annotation or any of the callers called: 1,360,327 genes. It is the only reference set that depends on the callers’ calls.

**Decoys.** Each test genome has seven decoys: DNA, made from the genome, that should hold no genes (main text). Every caller called them with the model it had trained on the real genome.

- **Reversed decoy:** the genome’s records reversed, not complemented (measure 3 counts its calls of 300 nt and more).
- **Two shuffled decoys:** two independent shuffles of the records that keep their dinucleotide composition (Altschul and Erickson 1985).
- **Markov decoy:** DNA drawn from a fifth-order Markov chain of the genome’s annotated intergenic DNA.
- **Three kinds of islands** (below), among them the shuffled-intergenic islands of measure 4.

Skuld sets its own gene threshold on another decoy, which it draws while it runs and which no measure uses (main text).

**Decoy islands.** On a long record with few genes, Prodigal-type dynamic programming reports fewer of its false calls. It links a gene to an earlier one only within about 1,000 candidate start and stop sites (roughly 25 kb), and only while the running score stays at zero or above. On a gene-poor record the chain of genes therefore breaks, and the caller reports only its best connected stretch. To count false calls as a caller makes them inside a genome, we inserted 10-kb pieces of decoy DNA (islands) at intergenic sites of the real genome, about one every 20 kb, and counted the calls inside them. There are three kinds of islands: from one of the two shuffled decoys, from the Markov decoy, and from the genome’s own intergenic segments after dinucleotide shuffling (the shuffled-intergenic islands).

# GeneMarkS-2’s and Prodigal’s options

We ran every caller at its default settings (Table 2). To check whether other settings would make GeneMarkS-2 or Prodigal call genes better, we changed their options one at a time on the 1,559 development genomes and compared each setting with the default run on the four main measures (Supplemental Table S4). We did not try combinations of options: GeneMarkS-2 alone has 34 advanced options that can change its calls, several of them with continuous values, so their combinations are far too many to run.

**GeneMarkS-2.** gms2.pl 1.15 lists 37 advanced options. Three change only its output. Of the other 34, eight act on every genome; we ran each of them, at one to four values, in 12 settings (Supplemental Table S4A). The other 26 act only on the genomes of one of GeneMarkS-2’s five genome groups (A, B, C, D and X), where they set the models of the sequence upstream of starts: motif widths, the length of upstream sequence used for training, spacer thresholds and the 16S rRNA tail. We ran each of these once below and once above its default (twice above for the spacer window sizes, which cannot go below their default of 1), in 52 settings. One of them, group C’s minimum match to the 16S rRNA tail, gms2.pl accepted but did not pass on to its commands (they kept a minimum match of 4), so its two settings repeat the default run. Each setting was a full run of gms2.pl as in the default run with one option changed, on each genome and its seven decoys, the decoys called with the model trained on the genome. We learned what each option does from gms2.pl’s help text, its logs and its model files.

**Prodigal.** Three options of Prodigal 2.6.3 change which genes it calls in a genome: -c (closed ends: no genes running off the ends of a sequence), -m (no genes across runs of N) and -n (bypass the Shine–Dalgarno trainer and force a full motif scan). We ran all three: -c and -m at training and at calling, -n at training only, because Prodigal refuses -n when it calls with an existing training file.

**Measures.** On the development genomes we built the conserved reference set and the short conserved genes by the same rules as on the test set and computed the four main measures with the same code. We compared each setting with the default run on the genomes for which both gave output. Supplemental Table S4B gives each change in percent, with its 95% interval from 2,000 bootstrap resamples of these genomes: for measures 1 and 2, the change in genes missed as a share of the default run’s count; for measures 3 and 4, the ratio to the default run (for measure 4, as in the main text, the geometric mean of the per-genome ratios) minus 1.

**Run-to-run differences.** Run twice at its default settings, GeneMarkS-2 gave the same calls for 1,479 of the 1,535 genomes that both runs completed. In the other 56, all in its genome groups C (52 of 184 such genomes) and D (4 of 133), 121 stops were called only in the first run and 120 only in the second, and 3,548 genes kept their stop but changed their start. On the four measures the two runs differed by at most 0.03%. On the 73 genomes with start evidence, a second default run gave the same calls for all but three of the 72 genomes it completed; GeneMarkS-2’s wrong starts were unchanged on sequenced N-termini and Ribo-seq starts and rose by one among the leaderless starts (308.3 to 309.3).

**Results.** No setting made GeneMarkS-2 better on all four measures (Supplemental Table S4B). Of the 12 settings of the eight options that act on every genome, four missed clearly fewer genes: a fixed atypical prior, a minimum atypical prior of 0.1 or 0.2, and motif finders without their location distribution. They missed 2.0–6.2% fewer conserved genes and 1.1–3.0% fewer short conserved genes, but each made more false calls: 1.1–5.9% more long calls on the reversed decoy and 11–33% more calls in the islands. The other eight changed no measure by more than 1.3%. Without the motif finders’ location distribution, GeneMarkS-2 gave output for all 1,559 genomes, including the 24 for which its default run gave none. The 52 settings of the group options showed the same trade-off. Five missed clearly fewer genes (1.0–3.1% fewer conserved genes and 0.6–2.7% fewer short conserved genes), and each made more false calls (0.4–1.5% more long calls on the reversed decoy and 5.4–9.6% more calls in the islands). Of the 12 that made clearly fewer calls in the islands, 11 missed clearly more conserved or short conserved genes; the twelfth, group A’s RBS motif width of 8, made 0.5% fewer long calls on the reversed decoy and 1.0% fewer calls in the islands, with no clear change in genes missed (−0.3% and −0.2%). Thirty-five of the 52 changed no measure by more than 1%. Per setting, GeneMarkS-2 gave no output for 9 to 78 genomes (24 at its default), most often with a promoter motif width of 8 (78 genomes in group C’s setting, 50 in group D’s). Prodigal’s -c changed no measure by more than 0.2%; -n made 1.3% fewer long calls on the reversed decoy and changed the other three measures by at most 0.6%; -m changed none. So no option we tried made GeneMarkS-2 or Prodigal better on all four measures: a setting that improved one measure made another worse, or changed little.

**Starts.** We also ran the 64 GeneMarkS-2 settings and Prodigal’s three switches on the 73 genomes with start evidence and scored their starts as in the main text, each on the genes that it and Skuld both call. On sequenced N-termini Skuld had fewer wrong starts than every setting: by 1.28 to 2.43 points against GeneMarkS-2’s settings (1.67 against its default) and by 1.98 to 2.17 points against Prodigal’s (2.17 against its default), every 95% interval below zero.

**Supplemental Table S4.** GeneMarkS-2’s and Prodigal’s options on the 1,559 development genomes. (*A*) The options we changed, with what their help text says they do, their default values and the values we tried. (*B*) Each setting against the default run, on the genomes for which both gave output: the change in each main measure in percent, with its 95% genome-bootstrap interval; the default runs’ own totals in the first row of each caller. Negative values mean fewer genes missed (measures 1 and 2) or fewer false calls (measures 3 and 4).

(*A*)

| Option | What it does | Default | Tried |
| --- | --- | --- | --- |
| GeneMarkS-2 `--fixed-native-atypical-prob` | fixes the prior probabilities of typical (native) and atypical genes | estimated for each genome (atypical: median 0.055) | fixed (atypical: 0.15 in all 1,559 model files) |
| `--min-atypical-prob` | sets the minimum prior probability of atypical genes | not stated; most likely 0.02, the lowest value in the default models (202 of 1,535 genomes; with 0.005 it goes lower) | 0.005, 0.05, 0.1, 0.2 |
| `--train-noncoding-on-full-genome` | trains the non-coding model on the whole genome | off | on |
| `--mgm-type` | type of model used for the atypical (MetaGeneMark) predictions | auto | bacterial; archaeal |

| Option | What it does | Default | Tried |
| --- | --- | --- | --- |
| `--max-iter` | maximum number of training rounds | 10 (all 10 used in 144 of the 1,559 default runs) | 20 |
| `--conv-thresh` | convergence threshold of training | 0.99 | 0.999 |
| `--fgio-dist-thresh` | distance threshold for identifying first genes in operons | 25 nt (in the default run’s log) | 40 nt |
| `--run-mfinder-without-spacer` | turns off the location distribution in the motif finders | off | on |
| GeneMarkS-2 `--group-a-width-rbs` | width of the RBS motif model (group A) | 6 | 4, 8 |
| GeneMarkS-2 `--group-a-rbs-upstream-length` | length of upstream sequence for training the RBS model (group A) | 20 | 15, 30 |
| GeneMarkS-2 `--group-a-percent-match-rbs` | minimum share of predicted RBS sequences that match the 16S rRNA tail (group A) | 0.5 | 0.3, 0.7 |
| GeneMarkS-2 `--group-b-width-rbs` | width of the RBS motif model (group B) | 6 | 4, 8 |
| GeneMarkS-2 `--group-b-rbs-upstream-length` | length of upstream sequence for training the RBS model (group B) | 20 | 15, 30 |
| GeneMarkS-2 `--group-b-min-match-promoter-rbs` | minimum run of matching nucleotides between promoter and RBS (group B) | 3 | 2, 4 |
| GeneMarkS-2 `--group-c-width-promoter` | width of the promoter motif model (group C) | 6 | 4, 8 |
| GeneMarkS-2 `--group-c-width-rbs` | width of the RBS motif model (group C) | 6 | 4, 8 |
| GeneMarkS-2 `--group-c-promoter-upstream-length` | length of upstream sequence for training the promoter model (group C) | 20 | 15, 30 |
| GeneMarkS-2 `--group-c-rbs-upstream-length` | length of upstream sequence for training the RBS model (group C) | 20 | 15, 30 |
| GeneMarkS-2 `--group-c-spacer-score-thresh` | minimum peak of the spacer distribution (group C) | 0.25 | 0.15, 0.35 |
| GeneMarkS-2 `--group-c-spacer-window-size` | window for the spacer distribution’s peak (group C) | 1 | 2, 3 |
| GeneMarkS-2 `--group-c-tail-16s` | 16S rRNA tail used to pick training sequences for the promoter model (group C) | TAAGGAGGTGA | TAAGGAGGT, TAAGGAGGTGATC |

| Option | What it does | Default | Tried |
| --- | --- | --- | --- |
| GeneMarkS-2 `--group-c-min-match-to-tail` | minimum run of matches to the 16S rRNA tail (group C) | 4 | 3, 5 |
| GeneMarkS-2 `--group-d-width-promoter` | width of the promoter motif model (group D) | 12 | 8, 16 |
| GeneMarkS-2 `--group-d-width-rbs` | width of the RBS motif model (group D) | 6 | 4, 8 |
| GeneMarkS-2 `--group-d-promoter-upstream-length` | length of upstream sequence for training the promoter model (group D) | 40 | 30, 50 |
| GeneMarkS-2 `--group-d-rbs-upstream-length` | length of upstream sequence for training the RBS model (group D) | 20 | 15, 30 |
| GeneMarkS-2 `--group-d-spacer-score-thresh` | minimum peak of the spacer distribution (group D) | 0.1 | 0.05, 0.2 |
| GeneMarkS-2 `--group-d-spacer-dist-thresh` | minimum distance for the spacer distribution (group D) | 14 | 10, 18 |
| GeneMarkS-2 `--group-d-spacer-window-size` | window for the spacer distribution’s peak (group D) | 1 | 2, 3 |
| GeneMarkS-2 `--group-x-width-rbs` | width of the RBS motif model (group X) | 6 | 4, 8 |
| GeneMarkS-2 `--group-x-rbs-upstream-length` | length of upstream sequence for training the RBS model (group X) | 20 | 15, 30 |
| GeneMarkS-2 `--group-x-upstream-signature-length` | length of the upstream-signature Markov model (group X) | 35 | 25, 45 |
| GeneMarkS-2 `--group-x-upstream-signature-order` | order of the upstream-signature Markov model (group X) | 2 | 1, 3 |
| GeneMarkS-2 `--group-x-tail-16s` | 16S rRNA tail used to pick training sequences for the RBS model (group X) | TAAGGAGGTGA | TAAGGAGGT, TAAGGAGGTGATC |
| Prodigal `-c` | closed ends: no genes running off the end of a sequence | off | on |
| Prodigal `-n` | bypasses the Shine–Dalgarno trainer and forces a full motif scan | off | on |
| Prodigal `-m` | no genes across runs of N | off | on |

(*B*)

| Setting | No output (of 1,559) | Genomes compared | 1. Conserved genes missed | 2. Short conserved genes missed | 3. Long calls on the reversed decoy | 4. Calls in the islands |
| --- | ---: | ---: | ---: | ---: | ---: | ---: |
| **GeneMarkS-2, default run: totals** | 24 | 1,535 | 6,601 | 10,120 | 392,106 (66.0 per Mb) | 63,989 (21.7 per Mb) |
| Default, run again | 24 | 1,535 | 0.0 (0.0 to +0.1) | 0.0 (0.0 to +0.1) | 0.0 (0.0 to 0.0) | 0.0 (−0.1 to +0.1) |
| Atypical prior fixed | 15 | 1,526 | −4.4 (−5.3 to −3.5) | −2.0 (−2.7 to −1.4) | +4.5 (+4.2 to +4.9) | +22.9 (+21.5 to +24.4) |
| Minimum atypical prior 0.005 | 22 | 1,532 | 0.0 (−0.2 to +0.1) | 0.0 (−0.2 to +0.1) | −0.1 (−0.2 to −0.1) | −0.2 (−0.6 to +0.2) |
| Minimum atypical prior 0.05 | 21 | 1,532 | −0.3 (−0.7 to 0.0) | 0.0 (−0.3 to +0.2) | +0.7 (+0.5 to +0.8) | +1.3 (+0.7 to +1.9) |
| Minimum atypical prior 0.1 | 13 | 1,529 | −2.8 (−3.5 to −2.1) | −1.1 (−1.7 to −0.6) | +2.8 (+2.5 to +3.0) | +11.6 (+10.5 to +12.7) |
| Minimum atypical prior 0.2 | 15 | 1,527 | −6.2 (−7.2 to −5.1) | −3.0 (−3.8 to −2.3) | +5.9 (+5.5 to +6.3) | +32.7 (+30.8 to +34.6) |
| Non-coding model on the whole genome | 23 | 1,535 | 0.0 (0.0 to +0.1) | 0.0 (0.0 to +0.1) | 0.0 (0.0 to 0.0) | +0.1 (0.0 to +0.1) |
| Atypical models bacterial | 22 | 1,535 | 0.0 (0.0 to 0.0) | 0.0 (0.0 to 0.0) | 0.0 (0.0 to 0.0) | 0.0 (−0.1 to +0.1) |
| Atypical models archaeal | 21 | 1,535 | 0.0 (0.0 to 0.0) | 0.0 (0.0 to 0.0) | 0.0 (0.0 to 0.0) | 0.0 (0.0 to +0.1) |
| At most 20 training rounds | 25 | 1,534 | 0.0 (−0.2 to +0.2) | 0.0 (−0.1 to +0.2) | 0.0 (0.0 to 0.0) | 0.0 (−0.1 to +0.2) |
| Convergence threshold 0.999 | 24 | 1,535 | 0.0 (0.0 to +0.1) | 0.0 (0.0 to +0.1) | 0.0 (0.0 to 0.0) | 0.0 (0.0 to +0.1) |
| First genes of operons at 40 nt | 24 | 1,517 | +0.2 (−0.1 to +0.5) | 0.0 (−0.2 to +0.3) | 0.0 (−0.1 to +0.1) | −0.1 (−0.7 to +0.5) |
| Motif finders without location distribution | 0 | 1,535 | −2.0 (−3.0 to −0.9) | −2.2 (−3.0 to −1.4) | +1.1 (+0.8 to +1.4) | +11.1 (+9.5 to +12.7) |
| Group A: RBS motif width 4 | 22 | 1,535 | +0.1 (−0.9 to +1.1) | −0.5 (−1.2 to +0.3) | +1.8 (+1.6 to +2.1) | +10.5 (+9.6 to +11.6) |
| Group A: RBS motif width 8 | 25 | 1,534 | −0.3 (−0.9 to +0.3) | −0.2 (−0.7 to +0.2) | −0.5 (−0.6 to −0.4) | −1.0 (−1.6 to −0.5) |
| Group A: upstream length for RBS training 15 | 24 | 1,535 | +0.8 (+0.1 to +1.5) | −0.1 (−0.6 to +0.5) | +0.4 (+0.3 to +0.5) | +2.2 (+1.5 to +2.9) |

| Setting | No output (of 1,559) | Genomes compared | 1. Conserved genes missed | 2. Short conserved genes missed | 3. Long calls on the reversed decoy | 4. Calls in the islands |
|---|---:|---:|---:|---:|---:|---:|
| Group A: upstream length for RBS training 30 | 25 | 1,534 | +0.3 (−0.2 to +0.8) | +0.1 (−0.3 to +0.4) | +0.2 (+0.1 to +0.3) | +0.6 (0.0 to +1.1) |
| Group A: share of RBS matching 16S 0.3 | 24 | 1,535 | +1.5 (+1.0 to +2.0) | +1.6 (+1.2 to +2.1) | −0.6 (−0.7 to −0.5) | −2.6 (−3.1 to −2.1) |
| Group A: share of RBS matching 16S 0.7 | 23 | 1,535 | −3.1 (−3.9 to −2.4) | −2.7 (−3.3 to −2.1) | +1.4 (+1.2 to +1.6) | +7.3 (+6.5 to +8.2) |
| Group B: RBS motif width 4 | 24 | 1,535 | +0.2 (−0.3 to +0.6) | +0.2 (−0.2 to +0.5) | +0.1 (0.0 to +0.2) | −0.3 (−0.9 to +0.2) |
| Group B: RBS motif width 8 | 24 | 1,535 | +0.2 (−0.3 to +0.5) | +0.2 (−0.1 to +0.5) | −0.2 (−0.3 to −0.1) | −0.5 (−1.0 to 0.0) |
| Group B: upstream length for RBS training 15 | 22 | 1,535 | 0.0 (0.0 to +0.1) | 0.0 (0.0 to +0.1) | 0.0 (0.0 to 0.0) | +0.1 (0.0 to +0.2) |
| Group B: upstream length for RBS training 30 | 24 | 1,535 | 0.0 (0.0 to 0.0) | 0.0 (0.0 to 0.0) | 0.0 (0.0 to 0.0) | +0.1 (0.0 to +0.2) |
| Group B: promoter–RBS match 2 | 18 | 1,535 | +0.4 (+0.2 to +0.7) | +0.4 (+0.2 to +0.6) | −0.2 (−0.3 to −0.1) | −1.5 (−2.0 to −1.0) |
| Group B: promoter–RBS match 4 | 23 | 1,535 | −0.1 (−0.2 to 0.0) | −0.1 (−0.2 to 0.0) | +0.1 (0.0 to +0.2) | +0.4 (+0.2 to +0.7) |
| Group C: promoter motif width 4 | 15 | 1,535 | +0.5 (+0.3 to +0.8) | +0.3 (+0.1 to +0.6) | −0.1 (−0.2 to +0.1) | −0.9 (−1.5 to −0.3) |
| Group C: promoter motif width 8 | 78 | 1,474 | +0.7 (+0.5 to +1.1) | +0.5 (+0.3 to +0.8) | −0.5 (−0.6 to −0.4) | −2.9 (−3.6 to −2.1) |
| Group C: RBS motif width 4 | 21 | 1,531 | +0.2 (0.0 to +0.5) | +0.1 (−0.1 to +0.4) | +0.2 (+0.2 to +0.3) | +0.9 (+0.5 to +1.3) |
| Group C: RBS motif width 8 | 20 | 1,531 | +0.1 (−0.1 to +0.3) | +0.2 (0.0 to +0.4) | −0.1 (−0.2 to −0.1) | −0.4 (−0.8 to +0.1) |
| Group C: upstream length for promoter training 15 | 16 | 1,535 | +1.1 (+0.8 to +1.4) | +0.9 (+0.6 to +1.2) | −0.7 (−0.8 to −0.6) | −4.1 (−4.9 to −3.3) |

| Setting | No output (of 1,559) | Genomes compared | 1. Conserved genes missed | 2. Short conserved genes missed | 3. Long calls on the reversed decoy | 4. Calls in the islands |
|---|---:|---:|---:|---:|---:|---:|
| Group C: upstream length for promoter training 30 | 15 | 1,535 | +1.1 (+0.8 to +1.4) | +0.9 (+0.6 to +1.2) | −0.7 (−0.8 to −0.6) | −4.1 (−4.9 to −3.4) |
| Group C: upstream length for RBS training 15 | 15 | 1,535 | +1.1 (+0.8 to +1.4) | +0.9 (+0.6 to +1.2) | −0.7 (−0.8 to −0.6) | −4.1 (−4.9 to −3.4) |
| Group C: upstream length for RBS training 30 | 23 | 1,531 | +1.1 (+0.7 to +1.4) | +0.8 (+0.5 to +1.1) | +0.2 (+0.1 to +0.2) | +0.5 (+0.1 to +1.1) |
| Group C: spacer peak threshold 0.15 | 26 | 1,531 | −1.5 (−2.0 to −1.1) | −1.5 (−1.9 to −1.0) | +0.9 (+0.8 to +1.2) | +6.4 (+5.6 to +7.3) |
| Group C: spacer peak threshold 0.35 | 19 | 1,535 | +0.6 (+0.3 to +0.8) | +0.5 (+0.3 to +0.7) | −0.4 (−0.5 to −0.3) | −2.0 (−2.6 to −1.5) |
| Group C: spacer window size 2 | 27 | 1,532 | −1.5 (−2.1 to −1.0) | −1.4 (−1.8 to −0.9) | +1.1 (+0.9 to +1.3) | +7.3 (+6.3 to +8.2) |
| Group C: spacer window size 3 | 27 | 1,531 | −2.4 (−3.0 to −1.7) | −2.0 (−2.6 to −1.5) | +1.5 (+1.3 to +1.8) | +9.6 (+8.5 to +10.6) |
| Group C: 16S rRNA tail TAAGGAGGT | 17 | 1,530 | +0.1 (−0.1 to +0.3) | 0.0 (−0.2 to +0.3) | −0.1 (−0.2 to 0.0) | −0.6 (−1.3 to 0.0) |
| Group C: 16S rRNA tail TAAGGAGGTGATC | 23 | 1,524 | +0.4 (+0.1 to +0.7) | +0.2 (0.0 to +0.5) | 0.0 (−0.1 to 0.0) | −0.1 (−0.7 to +0.4) |
| Group C: match to 16S tail 3 | 22 | 1,535 | 0.0 (0.0 to +0.1) | 0.0 (0.0 to +0.1) | 0.0 (0.0 to 0.0) | 0.0 (−0.1 to +0.1) |
| Group C: match to 16S tail 5 | 24 | 1,535 | 0.0 (0.0 to +0.1) | 0.0 (0.0 to +0.1) | 0.0 (0.0 to 0.0) | 0.0 (0.0 to +0.1) |
| Group D: promoter motif width 8 | 50 | 1,499 | +0.2 (0.0 to +0.3) | +0.3 (+0.1 to +0.5) | −0.1 (−0.1 to 0.0) | −0.5 (−0.8 to −0.2) |
| Group D: promoter motif width 16 | 9 | 1,533 | +0.1 (−0.1 to +0.2) | −0.1 (−0.2 to +0.1) | 0.0 (0.0 to +0.1) | +0.1 (−0.1 to +0.4) |
| Group D: RBS motif width 4 | 18 | 1,529 | +0.1 (−0.1 to +0.3) | +0.1 (−0.1 to +0.2) | 0.0 (0.0 to +0.1) | +0.3 (0.0 to +0.6) |
| Group D: RBS motif width 8 | 18 | 1,528 | 0.0 (−0.2 to +0.1) | 0.0 (−0.1 to +0.2) | 0.0 (0.0 to 0.0) | 0.0 (−0.3 to +0.3) |

| Setting | No output (of 1,559) | Genomes compared | 1. Conserved genes missed | 2. Short conserved genes missed | 3. Long calls on the reversed decoy | 4. Calls in the islands |
|---|---:|---:|---:|---:|---:|---:|
| Group D: upstream length for promoter training 30 | 12 | 1,531 | +0.4 (+0.2 to +0.7) | +0.8 (+0.5 to +1.1) | 0.0 (−0.1 to +0.1) | −1.5 (−2.0 to −1.0) |
| Group D: upstream length for promoter training 50 | 19 | 1,526 | 0.0 (−0.2 to +0.2) | −0.1 (−0.3 to +0.1) | 0.0 (−0.1 to 0.0) | +0.1 (−0.2 to +0.3) |
| Group D: upstream length for RBS training 15 | 19 | 1,528 | 0.0 (−0.2 to +0.2) | 0.0 (−0.1 to +0.2) | 0.0 (0.0 to +0.1) | +0.1 (−0.2 to +0.4) |
| Group D: upstream length for RBS training 30 | 35 | 1,512 | 0.0 (−0.2 to +0.1) | 0.0 (−0.2 to +0.1) | 0.0 (−0.1 to 0.0) | +0.4 (+0.1 to +0.8) |
| Group D: spacer peak threshold 0.05 | 27 | 1,532 | 0.0 (−0.2 to 0.0) | 0.0 (−0.2 to 0.0) | 0.0 (0.0 to 0.0) | +0.1 (0.0 to +0.3) |
| Group D: spacer peak threshold 0.2 | 18 | 1,535 | +0.1 (0.0 to +0.3) | +0.4 (+0.2 to +0.7) | −0.1 (−0.1 to 0.0) | −0.9 (−1.2 to −0.5) |
| Group D: spacer distance threshold 10 | 23 | 1,535 | 0.0 (−0.1 to 0.0) | 0.0 (0.0 to 0.0) | 0.0 (0.0 to 0.0) | +0.1 (0.0 to +0.2) |
| Group D: spacer distance threshold 18 | 23 | 1,534 | 0.0 (0.0 to +0.1) | +0.1 (0.0 to +0.2) | 0.0 (−0.1 to 0.0) | 0.0 (−0.1 to +0.2) |
| Group D: spacer window size 2 | 24 | 1,533 | −0.1 (−0.2 to 0.0) | 0.0 (−0.1 to +0.1) | 0.0 (−0.1 to 0.0) | +0.2 (−0.1 to +0.4) |
| Group D: spacer window size 3 | 27 | 1,532 | −0.1 (−0.2 to 0.0) | 0.0 (−0.2 to 0.0) | 0.0 (0.0 to 0.0) | +0.2 (0.0 to +0.4) |
| Group X: RBS motif width 4 | 23 | 1,535 | +0.1 (−0.2 to +0.4) | +0.2 (0.0 to +0.4) | 0.0 (0.0 to 0.0) | −0.1 (−0.3 to +0.1) |
| Group X: RBS motif width 8 | 24 | 1,535 | −0.1 (−0.3 to +0.2) | +0.1 (−0.1 to +0.3) | 0.0 (0.0 to 0.0) | −0.1 (−0.4 to +0.1) |
| Group X: upstream length for RBS training 15 | 24 | 1,535 | −0.2 (−0.5 to +0.1) | +0.1 (−0.1 to +0.3) | 0.0 (0.0 to +0.1) | 0.0 (−0.2 to +0.2) |
| Group X: upstream length for RBS training 30 | 22 | 1,535 | −0.1 (−0.3 to +0.2) | +0.1 (−0.1 to +0.3) | 0.0 (−0.1 to 0.0) | −0.1 (−0.2 to +0.1) |

| Setting | No output (of 1,559) | Genomes compared | 1. Conserved genes missed | 2. Short conserved genes missed | 3. Long calls on the reversed decoy | 4. Calls in the islands |
| --- | ---: | ---: | ---: | ---: | ---: | ---: |
| Group X: upstream signature length 25 | 21 | 1,535 | +0.1 (−0.2 to +0.4) | +0.1 (−0.1 to +0.4) | +0.1 (+0.1 to +0.2) | +0.6 (+0.3 to +0.8) |
| Group X: upstream signature length 45 | 23 | 1,535 | −0.1 (−0.3 to +0.2) | +0.1 (−0.1 to +0.3) | −0.1 (−0.1 to 0.0) | −0.2 (−0.5 to +0.1) |
| Group X: upstream signature order 1 | 21 | 1,535 | −1.0 (−1.5 to −0.6) | −0.6 (−1.0 to −0.3) | +0.4 (+0.3 to +0.5) | +5.4 (+4.5 to +6.4) |
| Group X: upstream signature order 3 | 25 | 1,534 | −0.1 (−0.5 to +0.3) | 0.0 (−0.3 to +0.3) | −0.2 (−0.3 to −0.1) | +0.9 (+0.5 to +1.2) |
| Group X: 16S rRNA tail TAAGGAGGT | 24 | 1,535 | −0.1 (−0.3 to +0.1) | 0.0 (−0.1 to +0.2) | 0.0 (−0.1 to 0.0) | 0.0 (−0.2 to +0.2) |
| Group X: 16S rRNA tail TAAGGAGGTGATC | 23 | 1,535 | 0.0 (−0.2 to +0.2) | 0.0 (−0.1 to +0.2) | 0.0 (−0.1 to 0.0) | +0.2 (0.0 to +0.4) |
| **Prodigal, default run: totals** | 0 | 1,559 | 7,220 | 10,428 | 1,122,424 (187.4 per Mb) | 606,613 (204.5 per Mb) |
| -c | 0 | 1,559 | −0.2 (−0.4 to 0.0) | 0.0 (−0.1 to +0.1) | 0.0 (0.0 to 0.0) | 0.0 (0.0 to +0.1) |
| -n | 0 | 1,559 | +0.5 (−0.4 to +1.4) | +0.5 (−0.4 to +1.3) | −1.3 (−1.5 to −1.1) | +0.6 (0.0 to +1.3) |
| -m | 0 | 1,559 | 0.0 (0.0 to 0.0) | 0.0 (0.0 to 0.0) | 0.0 (0.0 to 0.0) | 0.0 (0.0 to 0.0) |

## The main measures with their intervals

We compare two callers by the difference in genes missed (measures 1 and 2) and by the ratio of their false calls per Mb, the first caller’s over the second’s (measures 3 and 4): calls of 300 nt and longer on the reversed decoy, and calls inside shuffled-intergenic islands. For measure 4 we also compared the callers genome by genome, by the geometric mean over genomes of the per-genome ratios, with 0.5 added to each count so that a few genomes cannot decide it. Both give the same verdicts in every comparison; against GeneMarkS-2, the ratio of the totals is 0.109 (genome 95% interval 0.099–0.120) and the per-genome ratio 0.107 (0.097–0.116). The intervals are percentile 95% intervals from 2,000 bootstrap resamples of genomes and, because related genomes are not independent, of phyla. A caller is better on a measure when the whole of its genome interval favors it, and not worse when the interval’s upper end lies within 10% of the other caller’s count (for ratios, below 1.10). The phylum interval agrees when it gives the same verdict. Without its language model (Skuld − pLM), Skuld’s ratio of calls of 300 nt and longer on the reversed decoy, against GeneMarkS-2, was 0.942 (genome-bootstrap 95% interval 0.913–0.971).

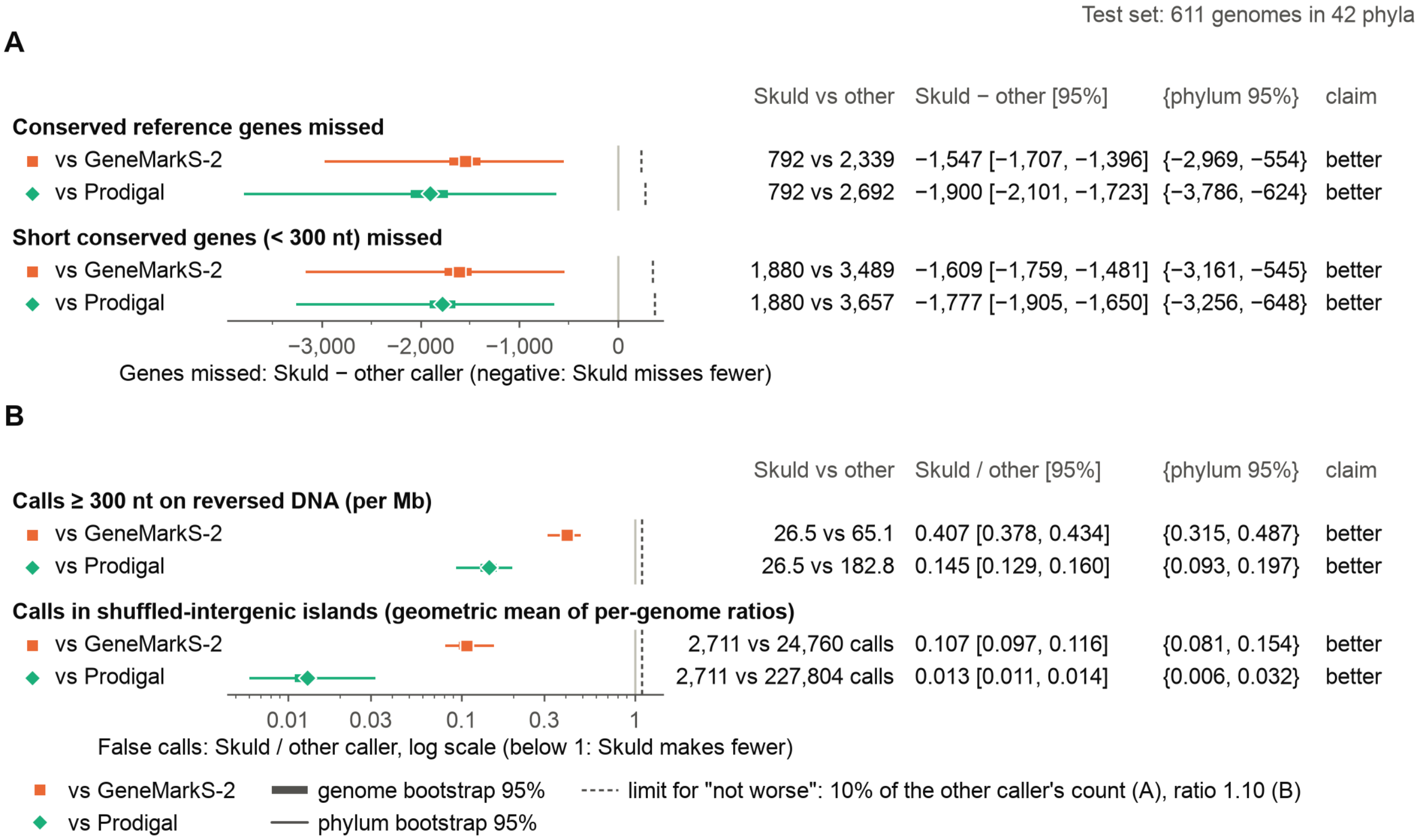

**Supplemental Figure S1.** The four main measures on the test set (611 genomes) against the other callers, with their bootstrap intervals (Fig. 2 gives the totals). (*A*) Genes missed, Skuld − other caller: conserved reference genes (measure 1) and short conserved genes (measure 2). (*B*) False calls, Skuld / other caller on a log scale: calls of 300 nt and longer per Mb on the reversed decoy (measure 3), and calls in shuffled-intergenic islands (measure 4). For the islands the plotted ratio is the genome-by-genome comparison, the geometric mean of per-genome ratios (0.107 against GeneMarkS-2); the totals are printed beside it (2,711 against 24,760, a ratio of 0.109). Thick bars: genome-bootstrap 95% intervals; thin bars: phylum-bootstrap 95% intervals; dashed lines: the limits for “not worse” (10% of the other caller’s count in *A*, a ratio of 1.10 in *B*). Values below 0 (*A*) or below 1 (*B*) favor Skuld.

## False calls on real DNA

Three checks count calls in the test genomes themselves that may be false (main text), for Skuld, Skuld − pLM, GeneMarkS-2 and Prodigal on the 611 genomes.

**Antisense calls.** Calls whose stop is not the stop of a conserved reference gene and that lie, for at least half their length, on the other strand of conserved reference genes. We counted those whose stop the annotation lacks.

**AntiFam.** Calls whose protein (code 11, the start codon translated as its amino acid) matches one of the 278 families of AntiFam 8.0 (Eberhardt et al. 2012) at the family’s gathering threshold (hmmsearch `--cut_ga`; Eddy 2011).

**Calls between genes without homologs in another phylum.** Calls whose stop the annotation lacks, whose protein has no homolog among the ORFs of genomes of another phylum (as for the annotated conserved genes) and that touch no annotated feature. We searched their proteins, if at least 20 amino acids long, against UniRef90 release 2026_01 (The UniProt Consortium 2025) with MMseqs2 (sensitivity 7.5; Steinegger and Söding 2017), keeping hits with $E \leq 10^{-5}$. A hit comes from another genus when the common taxon of the UniRef90 cluster is neither the genus of the call’s genome nor below it (NCBI Taxonomy). It is the same protein when at least 80% of both the call and the UniRef90 protein align. As a control, for each such call that only Skuld makes we drew one ORF of the same genome and length (30-nt bins; from the first ATG, GTG or TTG after the previous in-frame stop) that touches no annotated feature and no call of any caller; for 71 of the 4,298 calls no such ORF was left. Skuld’s calls match a protein from another genus 5.3 times as often as these control ORFs (95% interval 4.5–6.2). The intervals come from 10,000 resamples of the genomes, a genome’s calls of both groups resampled together.

**Supplemental Table S3.** False calls on real DNA in the 611 test genomes. (*A*) Calls of each kind. (*B*) The calls between genes without homologs in another phylum that only one caller makes, or all three, against UniRef90: calls searched, and those matching a protein from another genus, or the same protein from another genus, with the share and its 95% genome-bootstrap interval. Control: ORFs that no caller chose, matched to the first row.

(*A*)

| | Skuld | Skuld − pLM | GeneMarkS-2 | Prodigal |
| --- | ---: | ---: | ---: | ---: |
| Calls | 2,123,328 | 2,132,609 | 2,133,408 | 2,140,473 |
| Conserved reference genes called (of 1,322,717) | 1,321,925 | 1,321,265 | 1,320,378 | 1,320,025 |
| Antisense calls the annotation lacks | 305 | 486 | 677 | 1,024 |
| AntiFam matches | 271 | 327 | 434 | 1,253 |
| Calls between genes without homologs in another phylum | 14,017 | 17,134 | 10,085 | 24,346 |
| of them shorter than 300 nt | 12,268 | 15,020 | 9,906 | 21,488 |

(*B*)

| Calls between genes without homologs in another phylum | Searched | Protein from another genus | Share (95%) | Same protein from another genus | Share (95%) |
| --- | ---: | ---: | ---: | ---: | ---: |
| Skuld only | 4,297 | 1,093 | 25.4% (23.2–27.8) | 659 | 15.3% (13.6–17.2) |

| Calls between genes without homologs in another phylum | Searched | Protein from another genus | Share (95%) | Same protein from another genus | Share (95%) |
| --- | ---: | ---: | ---: | ---: | ---: |
| GeneMarkS-2 only | 5,131 | 692 | 13.5% (11.0–16.5) | 121 | 2.4% (1.3–4.0) |
| Prodigal only | 13,888 | 1,772 | 12.8% (11.5–14.0) | 706 | 5.1% (4.5–5.7) |
| All three (Skuld’s calls) | 3,073 | 850 | 27.7% (25.2–30.1) | 475 | 15.5% (13.6–17.4) |
| Control | 4,226 | 204 | 4.8% (4.1–5.7) | 47 | 1.1% (0.8–1.5) |

## Start evidence

The start evidence comes in three kinds (main text): starts from N-terminal sequencing, translation initiation sites from ribosome profiling, and leaderless starts from transcription start sites. A genome can have several evidence sets of one kind. We scored each gene once per kind. Every set of that kind that covers the gene judges the call’s start right (1) if it is among the starts the set supports, and wrong (0) if not; the gene’s score is the mean of these judgments, so a gene on which the sets disagree counts as partly wrong. We scored a gene for a pair of callers only if both called its stop with a complete start. Sets that share sequencing data or a gene list count only once. GeneMarkS-2’s calls come from one run at its default settings (its first run, replicate 1). It gave no output for *Aeropyrum pernix*.

**Starts set aside.** Ribo-seq with a drug that stalls ribosomes at starts (retapamulin, Onc112 or homoharringtonine) shows where translation begins. A start supported by any other evidence (N-terminal sequencing, a transcription start site, or a start predicted from standard Ribo-seq) is not where translation begins if no such drug-stalled profile of the genome supports it while one supports a start of the same gene at least two codons upstream in the same frame; we set such starts aside, and a gene left without a supported start leaves its set. The margin of two codons keeps a codon’s uncertainty in placing a peak or the initiator methionine from deciding. This set aside the starts of 159 genes (set names and counts in Supplemental Table S2):

- 110 genes of the N-terminal sets: Giess2017 (*Salmonella enterica* SL1344) 101, Shell2015 (*Mycobacterium tuberculosis*) 5, Gemayel2021_verified 2, UniProt2026_03 1 and Schulze2020 (*Haloferax volcanii*) 1;
- 45 genes with starts predicted from standard Ribo-seq: Giess2017 44 and Froschauer2025_authors 1;
- 4 genes with leaderless starts.

Giess2017’s 101 genes, of its 1,006, lost 123 starts. All but one of these are N-terminal peptides that the set marks as blocked rather than as a formylated initiator methionine, and 100 lie at least 30 codons inside the protein. In 73 more of its genes, 94 starts were set aside and another start stays. Each caller’s wrong starts on genes with sequenced N-termini fell by about 100 (Skuld 99, GeneMarkS-2 99, Prodigal 101), and no comparison changed.

# Patescibacteriota analyses

**Public genomes.** The 248 public assemblies are all NCBI assemblies at the level Complete Genome that NCBI Taxonomy or GTDB R232 placed in the Patescibacteriota in October 2026. The 184 we used fall in 162 species clusters (skani ANI of 95% or more).

**SD use.** We called genes with Skuld’s Prodigal mode, using Prodigal’s motif finder instead of its SD model, and with the genetic code chosen among 11, 4 and 25. We then classed each genome as follows.

- **SD strength.** The share of the genome’s genes with an SD 4-mer (AAGG, AGGA, GGAG, GAGG, AGGT or GGTG) 4–16 nt upstream of the start, minus the share of the same genes with one 29–41 nt upstream, a control window of similar composition.
- **SD rank.** We ranked all 256 4-mers by their enrichment in the 4–16-nt window over the control window, (count in the window + 1)/(count in the control + 1). The SD rank is the rank of the best SD 4-mer.
- **Class.** A genome uses SD if an SD 4-mer ranks first and its SD strength is at least 0.05. It shows no SD signal if no SD 4-mer is among the top five and its SD strength is below 0.02. Otherwise it shows a weak SD signal.
- **Anti-SD.** The sequence from 12 nt before to 30 nt after the 3′ end of the 16S rRNA gene, found by cmsearch (Infernal 1.1.5; Nawrocki and Eddy 2013) with Rfam’s SSU rRNA models (Ontiveros-Palacios et al. 2025). It is canonical if it contains CCTCC.

**Ribosomal proteins.** We searched all six-frame ORFs of each genome (stop to stop in the genome’s genetic code, at least 30 codons, including ORFs that cross the start of the circular contig) with two sets of profiles:

- the 64 bacterial families of Skuld’s Pfam set (hmmsearch, HMMER 3.4; Eddy 2011), with Pfam’s gathering thresholds and the best domain covering at least 60% of the profile;
- 55 KOfam profiles, with kofamscan 1.3.0’s thresholds (Aramaki et al. 2020).

A protein detected in a genome counts as missed by a caller (a missed call) if the caller calls no gene with the same stop as any of the ORFs in which we detected the protein.

# Genes both other callers miss: one test genome

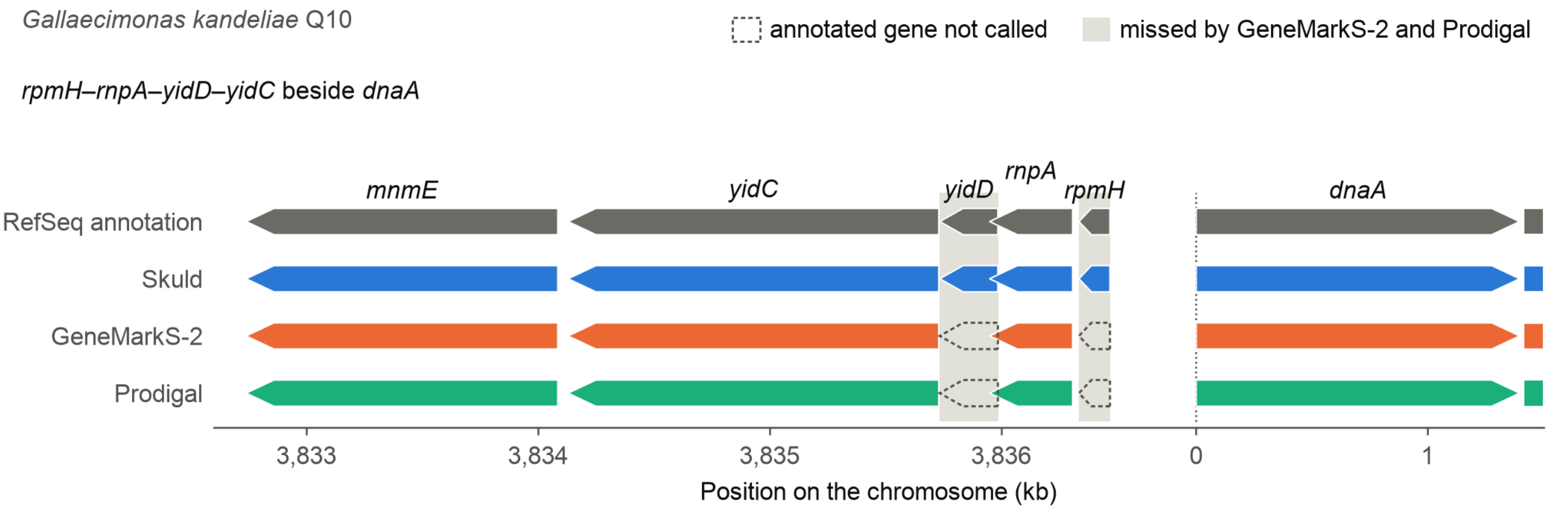

**Supplemental Figure S2.** Genes that Prodigal and GeneMarkS-2 both miss in one test genome, *Gallaecimonas kandeliae* Q10 (RefSeq reference genome; chromosome NZ_CP118480.1), with the RefSeq annotation’s genes and each caller’s calls; arrows point in the direction of transcription.

- The *rpmH–rnpA–yidD–yidC* operon beside *dnaA*; the dotted line marks the end and start of the circular chromosome’s sequence.
- Shaded: genes that GeneMarkS-2 and Prodigal both miss. Dashed outline: an annotated gene the caller does not call.
- Skuld calls *rpmH* (ribosomal protein bL34, 44 aa) and *yidD* (83 aa) as annotated; Skuld − pLM does too, even with its ribosomal-protein profile evidence switched off.
- On the test set, Skuld misses 1 of 541 *rpmH* genes, GeneMarkS-2 80 and Prodigal 137, and 40 of 578 *yidD* genes, which the other two often miss (171 and 142; Supplemental Note S5).
- Skuld − pLM misses 1 *rpmH* gene, 17 of the 33,641 ribosomal-protein genes and 1,452 of the conserved reference genes. Without its profile evidence it would miss 82, 525 and 1,752 (GeneMarkS-2: 703 and 2,339 of the last two; Prodigal: 694 and 2,692).

## Wrong starts with their intervals

The intervals come from 10,000 genome-bootstrap resamples; with fewer than 10 genomes, they are only a rough guide.

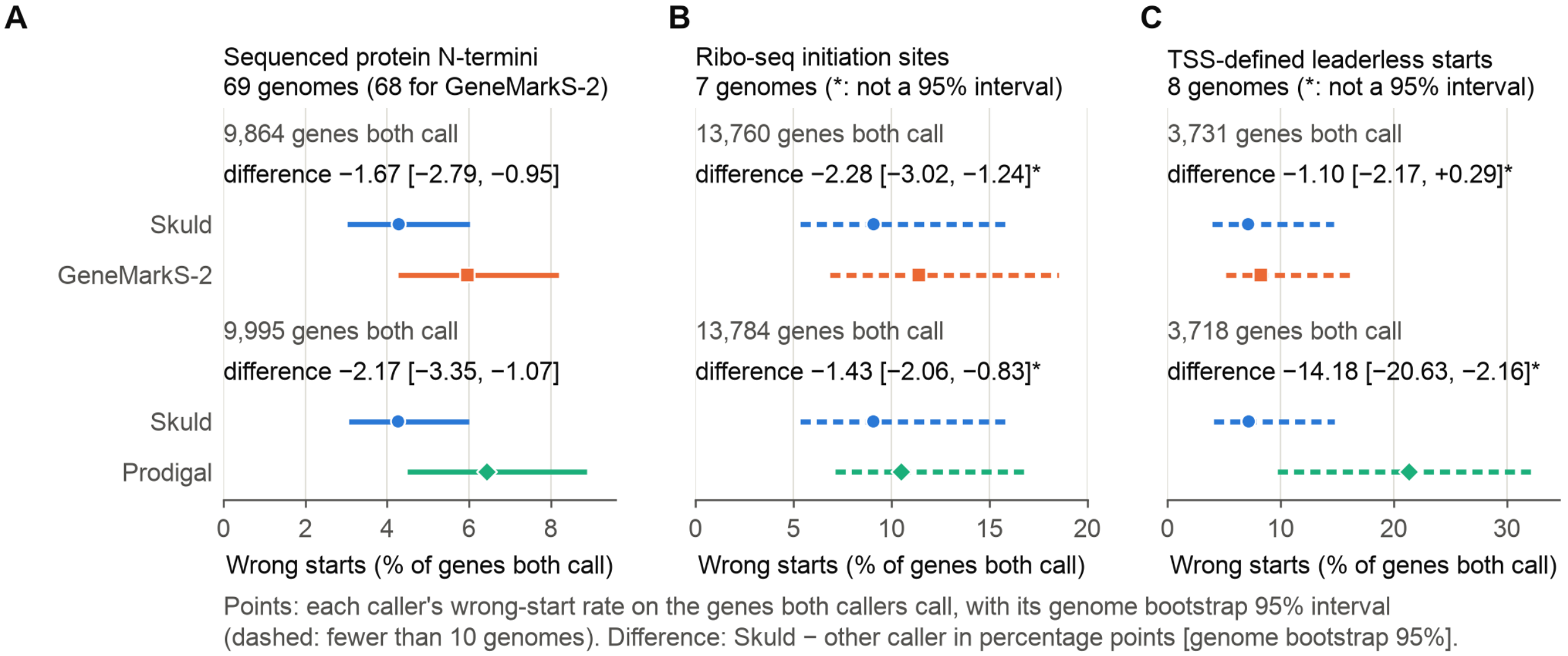

**Supplemental Figure S3.** Wrong starts on genes with experimental start evidence, compared on the genes both callers call with a complete start (Fig. 4 gives the counts): (*A*) sequenced protein N-termini (69 genomes; 68 for GeneMarkS-2; the start measure), (*B*) ribosome-profiling (Ribo-seq) initiation sites (7 genomes) and (*C*) leaderless starts from transcription start sites (TSS; 8 genomes). Points: each caller’s wrong-start rate with its genome-bootstrap 95% interval (dashed: fewer than 10 genomes, not 95% intervals). These intervals overlap; the claim rests on the paired difference, Skuld − other caller, printed above each pair in percentage points with its genome-bootstrap interval. All 73 genomes were used in development.

# Supplemental Note S1: How the language-model evidence was chosen and tested

**Skuld: a prokaryotic gene caller that weighs evidence from the genome, protein profiles and a protein language model**

Lauren Michelle Lui and Torben Noerup Nielsen

**Development genomes.** We fitted $x_0$ (Supplemental Methods) and chose the form and weight of the model’s evidence on 80 development genomes from RefSeq (30 GC-rich, 30 mid-GC, 20 AT-rich), and tested them on two more sets of 60.

**The candidates.** As evidence, the composition ratio alone (step 4) added false calls on the reversed decoy and in the islands, so the gains come from the language model. Many wrong-frame and decoy ORFs have an $x$ slightly above zero, which, summed over a long ORF, can lift it over Skuld’s threshold: uncentered, pLM-109Mf’s $xn$ at weight 0.3 cut missed set A genes (Supplemental Methods) by 128 on the 80 genomes but added 5,251 long calls on the reversed decoy. We therefore compared six candidates:

1. $(x - 0.1)n$ at weight 0.3;
2. $(x - 0.2)n$ at weight 0.3;
3. $(x - x_0)n$ at weight 0.2;
4. $(x - x_0)n$ at weight 0.3;
5. the fitted log-likelihood ratio of gene against wrong-frame ORF (step 6) at weight 1;
6. that ratio for ORFs of at least 100 residues, with $xn$ at weight 0.3 for shorter ones.

**The choice.** The selection rule (Supplemental Methods) takes, among the candidates that meet its four conditions on the 80 genomes, the one that cuts set A misses most. The choice must also pass the selection rule on the two sets of 60, with no main measure worse there than without a language model (no 95% interval of the difference wholly above zero). The selection rule chose $(x - x_0)n$ at weight 0.3.

**The rule for the default.** A language model goes into Skuld’s default if, on the test set against Skuld without one, it is not worse on any main measure, better on at least two (“not worse” and “better” as in the main text) and, like Skuld without one, better than GeneMarkS-2 and Prodigal on N-terminal starts. Otherwise it would stay an option.

**The final form.** We rebuilt the candidate ORFs, background and $x_0$ from the final version’s own first pass, so that one version makes both passes, and applied the selection rule. Only $(x - x_0)n$ passed, at both weights: the fixed shifts added long calls on the reversed decoy, overall or in archaea, and the last two cut island calls by only 30% and 2.6%. Weight 0.3 cut set A misses by 88 genes, against 82 at 0.2, so the selection rule chose it; it also cut island calls by 79.8% (67.9% at 0.2) and long calls on the reversed decoy by 10,981 (7,960). It passed the selection rule on both sets of 60 and was better there than Skuld without a language model on all four main measures. On the 611 test genomes it met the rule for the default: better on all four, and its start results equaled those of Skuld − pLM (main text).

**pLM-109Mf and pLM-109M.** pLM-109M went through the same steps, with the same choice: $(x - x_0)n$ at weight 0.3. On the 80 genomes and both sets of 60, pLM-109Mf missed fewer set A genes than pLM-109M (116 against 127, 136 against 144 and 104 against 121) and made fewer calls in the islands (280 against 308, 308 against 397 and 332 against 393). Skuld uses pLM-109Mf by default; an option selects pLM-109M.

# Supplemental Note S2: Stronger profile evidence for short ribosomal-protein genes

**Skuld: a prokaryotic gene caller that weighs evidence from the genome, protein profiles and a protein language model**

Lauren Michelle Lui and Torben Noerup Nielsen

With 20 units of profile evidence, as after the change in Supplemental Note S3, some short ribosomal-protein genes, bL36 among them, still fell below Skuld’s gene threshold: the evidence did not lift their best start above it. We raised the evidence to 40 units, the smallest of the values we tried (25, 30, 35 and 40) that lifted the missed bL36 genes above the threshold.

On 604 development genomes, 40 units added 13 annotated ribosomal-protein genes and 2 other calls, removed 2, moved no start and added 4 calls on their reversed decoys.

On the test set (then 615 genomes; measures on the 601 with output from all three callers), the change had to keep every claim (better than GeneMarkS-2 on main measures 1, 2 and 4 and not worse on 3; better than Prodigal on all four) and the start result (fewer wrong starts than both callers on genes with sequenced N-termini). It met every condition. In the test genomes it added 11 genes, all shorter than 300 nt and 7 of them annotated ribosomal-protein genes, removed 1, moved 1 start and added 4 calls on the reversed decoy.

Skuld’s default uses 80 units of profile evidence, chosen with its eight composition classes on development genomes and on unpublished complete genomes from our long-read metagenomes.

# Supplemental Note S3: The higher threshold for long ORFs

**Skuld: a prokaryotic gene caller that weighs evidence from the genome, protein profiles and a protein language model**

Lauren Michelle Lui and Torben Noerup Nielsen

**The first run.** In the test’s first run, on the 615 genomes the test set then held (measures on the 601 with output from all three callers), Skuld was better than Prodigal on all four main measures and than GeneMarkS-2 on measures 1, 2 and 4. On measure 3 it made 71.4 calls of 300 nt and longer per Mb of reversed DNA, against 65.6 for GeneMarkS-2 in its first runs (one thread, retried with up to four threads where it failed). The ratio was 1.088 (95% interval 1.057–1.117); its upper bound exceeded 1.10, so “not worse” failed.

**The change and its value.** We raised the threshold of ORFs of 300 nt and longer when Skuld calls genes; training is unchanged. We compared five values, 0, 0.5, 1, 1.5 and 2 score units, on two sets of development genomes, 546 and 593 complete RefSeq genomes for which all three callers gave output. We took the smallest value with which, on both sets, Skuld made at most as many long calls on the reversed decoy as GeneMarkS-2 and stayed better than GeneMarkS-2 on the other three main measures and than Prodigal on all four.

The long calls decided: half a unit brought their ratio to 0.987 on the first set but left it at 1.011 on the second; one unit was the smallest value that met every condition on both (0.957 and 0.981; Table). Each half unit removed about 3% of these calls and made Skuld miss 31 to 48 more conserved reference genes, nearly all of 300 nt and longer.

**Table.** Long calls on the reversed decoy (ratio Skuld / GeneMarkS-2) and conserved reference genes missed (Skuld − GeneMarkS-2) on the two development sets, by units added to the threshold of long ORFs; 0 is the first run’s value.

| Units added | Long calls, first set | second set | Genes missed, first set | second set |
|---:|---:|---:|---:|---:|
| 0 | 1.018 | 1.042 | −609 | −631 |
| 0.5 | 0.987 | 1.011 | −578 | −588 |
| 1 | 0.957 | 0.981 | −537 | −549 |
| 1.5 | 0.928 | 0.952 | −493 | −502 |
| 2 | 0.900 | 0.923 | −457 | −454 |

**The check on the test set.** We then ran Skuld with one unit on the test set. Its long calls on the reversed decoy came to 1.028 times GeneMarkS-2’s (0.999–1.054), within the limit for “not worse”, and it stayed better than both callers on the other three main measures. The value was chosen on the development genomes; the test set only checked it.

**What the change removed.** In the 615 test genomes, the change removed 954 of Skuld’s 2,136,040 calls and added 67, nearly all shorter than 300 nt. Of the 954, 444 were genes in the RefSeq annotation (220 with a named product, 224 hypothetical proteins), 21 ended at a pseudogene’s stop codon and 489 were not annotated; 797 were 300 to 599 nt long. On the reversed decoys of the same genomes it removed 9,352 calls of 300 nt and longer. So it removed few calls from the real genomes (0.04%), nearly half of them annotated genes, and about ten times as many from the reversed decoy.

Skuld’s default uses three units in place of one, chosen with four other changes on development genomes (Supplemental Note S4).

# Supplemental Note S4: Five later changes and their two test runs

**Skuld: a prokaryotic gene caller that weighs evidence from the genome, protein profiles and a protein language model**

Lauren Michelle Lui and Torben Noerup Nielsen

After the two changes of Supplemental Notes S2 and S3, we made five more and ran the test set twice. Both runs called the 615 genomes the test set then held; their measures come from the 609 with output from all three callers. We later replaced two genomes and added two (Methods; Supplemental Methods).

**The five changes.**

1. Skuld adds GeneMarkS-2’s gene-length log-odds (Lomsadze et al. 2018), at most its value at 300 nt, to the coding statistic.
2. The library class, before limited to ORFs of 300 nt and longer, can explain ORFs of every length, held back below 300 nt by its own length term.
3. Skuld draws its calibration decoy from a second-order instead of a fifth-order Markov chain, with a quarter of the earlier limits on its calls.
4. ORFs of 300 nt and longer must score three units more than shorter ones, not one.
5. Skuld calls no gene lying at least half inside an rRNA gene.

We chose them on three sets of development genomes (1,559 genomes). Shorter ORFs stayed one unit above the threshold: of the three settings we tried for them, this one kept the short calls on one set’s decoys at their earlier rate.

**The condition.** The changes had to keep every claim (better than GeneMarkS-2 on main measures 1, 2 and 4 and not worse on 3; better than Prodigal on all four) and the start result (fewer wrong starts than both on genes with sequenced N-termini).

**The first run of the changes.** They met the condition. Skuld missed 186 fewer conserved reference genes and 316 fewer short conserved genes than before, made 1.027 times GeneMarkS-2’s long calls on the reversed decoy (0.999–1.056) and kept its start results. But it missed 36 of the 33,537 annotated ribosomal-protein genes, against 26: it lost 11 that the earlier version called, six bS22, two bL37 and one bTHX gene of 90–99 nt, a uL30-family and an eL40 gene, and gained one. None had passed a profile before; Pfam has no bacterial bS22 family and covers bL37 and bTHX only in part.

**The three profiles.** We built profiles for bS22, the 32-residue form of bL37 and bTHX from RefSeq proteins (O’Leary et al. 2016), leaving out these families’ proteins in the test genomes of the time, and set their thresholds on unannotated ORFs of 121 development genomes and their decoys (Supplemental Methods). On the three development sets, they cut ribosomal-protein genes missed from 31, 31 and 31 to 21, 19 and 17. One genome added to the test set later, *Roseimaritima multifibrata*, has a bL37 identical to one of the 178 bL37 training proteins; Skuld calls this gene, and GeneMarkS-2 and Prodigal miss it.

**The second run, with the profiles.** It also met the condition; its main measures and start results equaled the first run’s but for 8 more long calls on the reversed decoy. It missed 18 ribosomal-protein genes. Against the version before the changes, it gained seven bS22 and two bL37 genes through the new profiles and one eL40 gene, and lost a uL30-family and an eL40 gene, of families the profiles do not cover. A preset with these settings reproduced the second run’s calls on all 615 genomes.

A later test run with 24 composition classes in place of three made more short intergenic calls; Skuld uses eight classes and 80 units of profile evidence, chosen on development genomes and on unpublished complete genomes from our long-read metagenomes (Methods).

# Supplemental Note S5: What the three callers still miss

**Skuld: a prokaryotic gene caller that weighs evidence from the genome, protein profiles and a protein language model**

Lauren Michelle Lui and Torben Noerup Nielsen

This note analyzes the misses of Skuld − pLM, Skuld without its language model, because its per-start scores are available. On the 611 test genomes it missed 1,452 of the 1,322,717 conserved reference genes (main text, measure 1; Skuld, with its language model, 792), GeneMarkS-2 2,339 and Prodigal 2,692. Of Skuld’s 792 missed genes, GeneMarkS-2 and Prodigal both also missed 439, Prodigal alone also missed 119, GeneMarkS-2 alone 70, and Skuld alone missed 164; GeneMarkS-2 alone missed 1,090 genes and Prodigal alone 1,394. The note asks which genes these are and why each caller misses them.

**How the misses were sorted.** A reference gene is missed when the caller does not call its stop codon. For each missed gene we recorded whether the RefSeq annotation has a protein-coding gene with the same stop, which of the other callers miss it, the posterior probability that the ORF is a gene (from the per-start output of Skuld − pLM), and whether Skuld, with the language model’s evidence, calls it. For the genes that no caller calls and the annotation lacks, we searched their proteins against the annotated proteins of the test genomes (MMseqs2; $E \leq 10^{-10}$, the alignment covering at least half of both proteins, as for the reference set). A gene whose protein has annotated homologs in at least two other phyla is likely real; for one without, there is no such evidence. As a control, 998 of 1,000 reference genes that all three callers call have annotated homologs in two or more other phyla.

**Table.** Conserved reference genes missed on the test set (611 genomes), by which callers miss them

| | Skuld − pLM | GeneMarkS-2 | Prodigal |
| --- | ---: | ---: | ---: |
| Missed | 1,452 | 2,339 | 2,692 |
| missed by all three callers | 737 | 737 | 737 |
| missed by this caller and one other | 464 | 628 | 720 |
| missed by this caller only | 251 | 974 | 1,235 |
| of the missed, in the RefSeq annotation | 1,095 | 1,907 | 2,304 |

**Most of the misses are shared.** Of the 1,452 misses of Skuld − pLM, 1,201 are missed by at least one other caller, and 737 by both (Table). Of these 737, 445 are in the RefSeq annotation, all but one placed there by protein-homology or protein-family evidence rather than by GeneMarkS-2+’s prediction, and 422 have annotated homologs in two or more other phyla. Most come from a few families:

- YidD, the membrane protein insertion efficiency factor: 76 genes, 62 of them shorter than 300 nt;
- transposases: 62, of which 37 lie in *Bacterioplanes sanyensis*, most of them copies of one insertion element;
- DUF2256 proteins: 61, 59 of them short;
- toxin–antitoxin genes: 37, 34 of them short;
- GDCCVxC (seleno)proteins: 18, all short;
- the very short patch repair endonuclease Vsr: 11.

With the language model’s evidence, Skuld calls 282 of the 445, among them 54 YidD genes and 50 transposases.

**The misses of Skuld with its language model.** Of the 792 genes that Skuld misses, the 164 that only Skuld misses are annotated protein-coding genes (163 of them), longer than the other misses (median 616 nt; 5 shorter than 300 nt) and spread thinly over 118 genomes. Skuld − pLM calls 113 of them, so the language model’s evidence cost Skuld these genes. The 439 genes that all three callers miss look different. Most of them, 273, are in no annotation, and 203 of these overlap an annotated gene (131 on the same strand, 111 on the other, some on both). Only 35 of the 203 have homologs that are annotated genes in two or more other phyla, as 998 of 1,000 reference genes that all three callers call do, and 163 have none in any other phylum; of the 74 that lie at least half inside an annotated gene, 68 have none. Nearly half of the 166 annotated ones are shorter than 300 nt (79), and 68 of them overlap another annotated gene on the same strand. The language model plays no part in these shared misses: Skuld − pLM also misses all but 6 of them.

**Genes that no caller calls and the annotation lacks.** The other 292 shared misses are in no annotation:

- 77 lie mostly inside an annotated gene on the same strand, in another frame;
- 149 have no annotated homologs in two or more other phyla, and nothing shows that they encode proteins: they overlap pseudogenes (30), parts of rRNA genes (22) or nothing annotated (97);
- 66 have annotated homologs in two or more other phyla:
  - 40 are pieces of broken genes: 31 overlap an annotated pseudogene, most of them beside a pseudogene or gene with the same product, and 9 cover only part of their homologs;
  - 26 look like whole genes that every caller and the annotation miss.

Of the 26, twelve differ in GC content from their genome by five percentage points or more, as horizontally transferred genes often do (for example an IS3-family transposase at 39% GC in a genome of 60%, an ImmA/IrrE-family metallo-endopeptidase and an AP2-domain protein). Six are overlapped by a called gene. In *Isoptericola* sp. AK164, a 1,341-nt NAD(P)-dependent alcohol dehydrogenase with annotated homologs in 24 phyla overlaps the 3′ end of an annotated ABC-transporter permease on the other strand by 298 nt. That is more than the 200 nt that Prodigal and Skuld allow between genes on opposite strands, and each caller calls the permease alone. Eight are short, with a weak coding signal, among them five ORFs of 54 to 83 codons whose annotated homologs are named uracil-DNA glycosylase.

**What holds back the genes that Skuld − pLM misses and another caller calls.** Skuld calls a gene when the score of the ORF’s best start, a coding score plus a start score, wins in the dynamic programming. For each of the 715 genes that Skuld − pLM misses and GeneMarkS-2 or Prodigal calls, we compared the two scores with those of the genes it calls in the same genome: the coding score with called genes of similar length (0.8 to 1.25 times), the start score with all called genes. Of the 715, 221 have a coding score below the 5th percentile of the called genes and a normal start score; the language model’s evidence recovers 153 of them. Another 246 have a start score below the 5th percentile and a normal coding score: 43% of them start with GTG or TTG (17% of the called genes) and 66% have an RBS score below the 5th percentile, so the start model holds back genes without a Shine–Dalgarno site. Of the rest, 146 are weak in both and 102 in neither; three fifths of these last are shorter than 300 nt.

Most lie close to the threshold: of the 251 genes that only Skuld − pLM misses, 153 have a posterior between 0.1 and 0.5 and 54 one of 0.5 or more. Weighting the start score less is no remedy. On all 1,163 genomes of two development sets, we halved its weight in deciding whether an ORF is a gene and left the choice of start unchanged. That cut the conserved reference genes missed from 15,518 to 15,433 but added 5.3% long calls on the reversed decoy. With its threshold set to make as many of those calls as the unchanged version, it missed about 60 more.

**Adding back the likely genes that the best parse leaves out does not pay.** ORFs with a posterior of 0.5 or more that the single best set of calls of Skuld − pLM leaves out are, by its own estimate, about as likely to be genes as not. On the two sets of 60 development genomes of Supplemental Note S1, calling them too would have recovered 15 of 548 and 16 of 914 missed conserved reference genes, at the cost of 11% and 13% more calls in shuffled-intergenic islands and 7% and 5% more long calls on the reversed decoy; above a posterior of 0.7, 5 and 0 genes for about 1% more long calls. Skuld does not add them.

**Artifacts of the reference set.** ORFs in rRNA genes and over tRNA genes pass the conservation test because those RNAs are conserved, and no caller should call them; the reference set’s cleaning removes them (Supplemental Methods).

**In short.** The whole genes that every caller and the annotation miss fail for three reasons: a composition unlike that of the genome’s typical genes, an overlap with another gene too long for the callers, and the weak signal of short genes. The same three, and a start score that holds back genes without a Shine–Dalgarno site, account for most of the misses of Skuld − pLM.

# Supplemental Note S6: Shine–Dalgarno use differs between lineages of the Patescibacteriota

**Skuld: a prokaryotic gene caller that weighs evidence from the genome, protein profiles and a protein language model**

Lauren Michelle Lui and Torben Noerup Nielsen

The Patescibacteriota are a large radiation of small-genome bacteria known mostly from metagenomes (Brown et al. 2015), and whether they start translation at SD sites has not been settled across the group. We measured SD use in the 184 public complete Patescibacteriota genomes, in 11 classes, 39 orders and 162 species clusters. SD strength compares how often an SD motif occurs 4–16 nt upstream of a genome’s called starts with how often it occurs 29–41 nt upstream; we also read the anti-SD sequence at the 3′ end of each genome’s 16S rRNA (Methods, below).

SD use differs between lineages (Supplemental Fig. S4): 77 genomes use SD, 26 show a weak signal and 81 none. All 63 genomes of the class Saccharimonadia use SD, as do both genomes each of the classes UBA1384 and Kazan-3B-28. At the other extreme, no genome shows an SD signal in five orders of Gracilibacteria (3–6 genomes each) or in the order Minisyncoccales (9), so these lineages lack SD use; in the class Dojkabacteria, 7 of 8 genomes show none and one a weak signal. Of all 31 Gracilibacteria, 28 show none and 3 a weak signal. Other classes are mixed: Minisyncoccia, Microgenomatia and Patescibacteriia each hold genomes of all three kinds (Supplemental Fig. S4B). A caller that assumed SD for the Patescibacteriota as a whole, or no SD, would be wrong for many of their genomes.

The anti-SD does not determine SD use: 21 genomes carry the canonical anti-SD CCTCC (19 of them at the 16S end itself) yet show no SD signal, as *Bacteroides thetaiotaomicron* does, and 4 with a variant anti-SD use SD. Variants are concentrated in Minisyncoccia (37 of its 46 genomes) and Gracilibacteria (26 of 31).

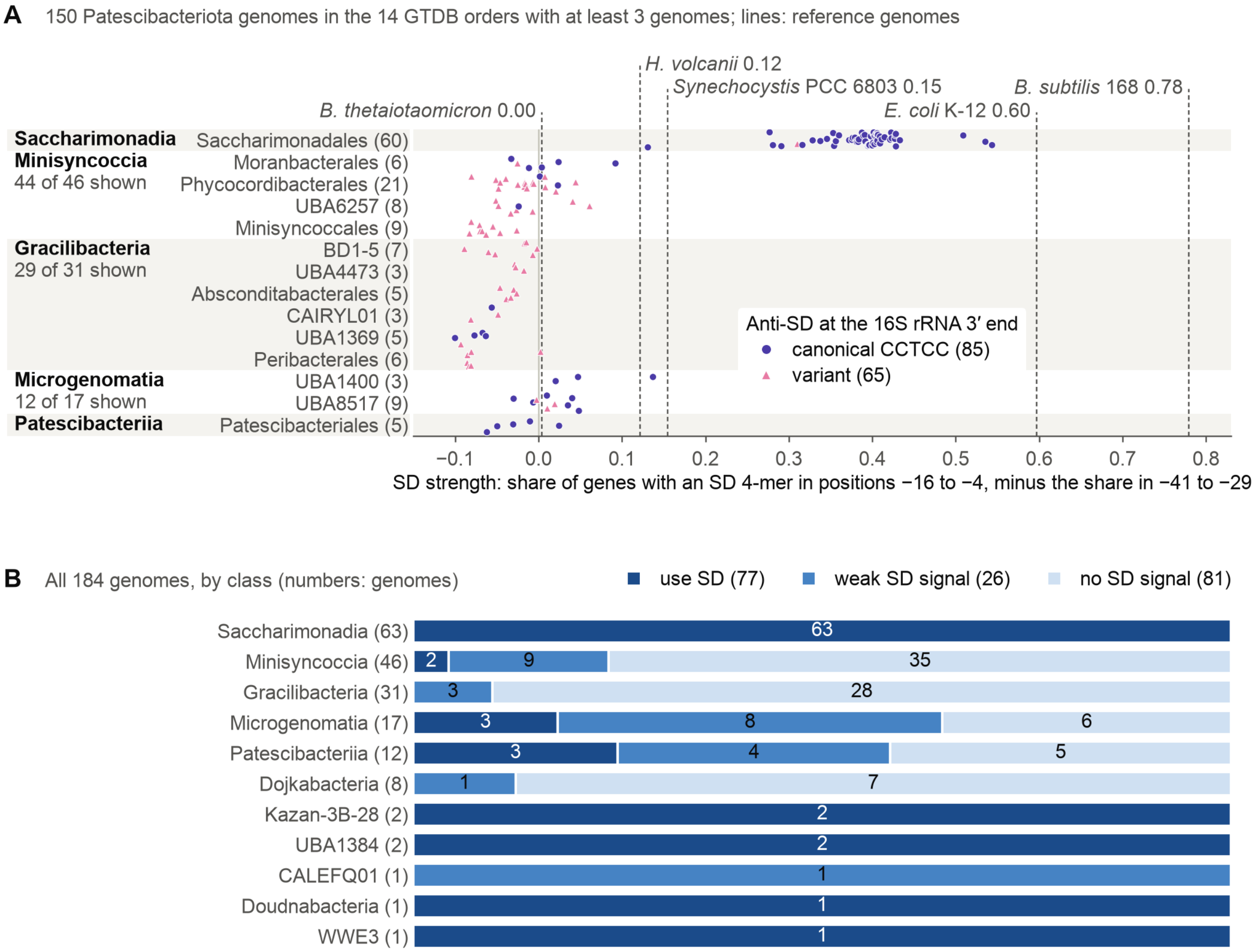

**Supplemental Figure S4.** Shine–Dalgarno use in the 184 public complete Patescibacteriota genomes. (*A*) SD strength of the 150 genomes in Genome Taxonomy Database (GTDB) R232 orders with at least three genomes. Each point is a genome: the share of its genes with an SD 4-mer 4–16 nt upstream of the start minus the share 29–41 nt upstream; color and marker give its 16S rRNA anti-SD (canonical CCTCC or variant). Dashed lines: five reference genomes. (*B*) All 184 genomes by class: the genomes that use SD, show a weak SD signal or show none (Methods, below).

## Methods

The genomes are the 184 public complete Patescibacteriota genomes of the main text (Methods, “Patescibacteriota genomes and analyses”). We read SD use from genes called by Skuld’s Prodigal mode with Prodigal’s motif finder in place of its SD model. We classed each genome as using SD, showing a weak SD signal or showing none (Supplemental Methods, “Patescibacteriota analyses”). We read the anti-SD near the 3′ end of the 16S rRNA that cmsearch (Infernal 1.1.5; Nawrocki and Eddy 2013) found with Rfam’s SSU models (Ontiveros-Palacios et al. 2025). A lineage uses or lacks SD only if all its genomes do.

# Supplemental Note S7: Skuld’s missed ribosomal-protein genes in the Patescibacteriota genomes

**Skuld: a prokaryotic gene caller that weighs evidence from the genome, protein profiles and a protein language model**

Lauren Michelle Lui and Torben Noerup Nielsen

In the 184 public complete Patescibacteriota genomes, Skuld missed 14 of the detected ribosomal-protein genes, in 8 of the 9,245 detected genome–protein pairs (Results). We looked at each of the 14. We called a missed gene broken when another ORF on the same strand, within 300 nt, carried a Pfam hit to the same protein (hmmsearch with the families’ gathering thresholds, as in the detection), and we noted whether the two pieces lie in the same frame, joined by a stop codon, or in two frames, as a frameshift leaves them. For each genome we took the sequencing technology and the assembler from its NCBI assembly record.

Eight of the 14 missed genes are pieces of seven broken genes (table below). Six of the seven are broken by a frameshift, and all six lie in four genomes assembled from Nanopore reads alone: two assembled with Canu from PromethION reads, and two from the Microflora Danica project, assembled with mmlong2. The seventh, a bL27 gene in a genome assembled from Illumina reads, is broken by a TGA codon in its own frame; Skuld calls its first piece. Insertions and deletions are the typical errors of Nanopore reads and leave frameshifts; a substituted base, the typical error of short reads, can leave a stop codon. Four of the five genomes with a broken gene are Nanopore-only, where fewer than two would be expected from the 64 such genomes among the 184 (hypergeometric $P = 0.05$), and none of the 70 genomes assembled from PacBio reads alone or from long and short reads together has one. Whether a break lies in the assembly or in the genome cannot be told without the reads; the link with Nanopore-only assemblies points to the assembly.

No caller can call a broken gene whole, but the callers call some of the pieces. In GCA_016699105.1, the two L6 domains of uL6 lie in two overlapping frames; Skuld’s gene model alone, GeneMarkS-2 and Prodigal all call the piece with the first domain, which runs on in the wrong frame after the shift, and nobody calls the piece with the second. In GCA_963716145.1, the front of uL22 (positions 1–49 of its Pfam profile) and the back (40–104) lie in two frames; Skuld’s gene model alone and Prodigal call the back piece, whose first codons are in the wrong frame. Skuld’s language-model evidence voted both pieces out, so both count as missed for Skuld. They are the two of its 14 missed genes that its gene model alone called.

Of Skuld’s other six misses, two were detected only by KOfam, whose profiles Skuld does not use; three have a Pfam hit but no ATG, GTG or TTG start that keeps at least 80% of its alignment, so the profile evidence cannot make a gene of them; and one, a bL35 gene (an ORF of 80 aa), was missed although its evidence reached it. Four of these six are also in Nanopore-only genomes. In all, 11 of Skuld’s 14 missed genes are in Nanopore-only genomes, which hold 35% of the detected genes, and 7 of the 10 genomes in which Skuld missed a gene are Nanopore-only, where about 3.5 would be expected ($P = 0.02$). The misses of GeneMarkS-2 and Prodigal are of another kind: 10 of GeneMarkS-2’s 284 missed genes and 10 of Prodigal’s 540 are pieces of broken genes, and 43% and 21% of their missed genes are in Nanopore-only genomes; nearly all are intact genes (Results).

Skuld’s 14 missed genes, broken genes first. Length: the missed ORF, in amino acids. The last column: whether Skuld’s gene model alone, GeneMarkS-2 and Prodigal call that ORF (a call ending at its stop on its strand).

| Genome | Assembled from | Protein | Length (aa) | Why Skuld missed it | Gene model alone / GeneMarkS-2 / Prodigal |
| --- | --- | --- | ---: | --- | --- |
| GCA_016699105.1 | Nanopore only | bL17 | 60 | broken gene (frameshift); the other piece 72 aa | no / no / no |
| GCA_016699105.1 | Nanopore only | uL6 | 125 | broken gene (frameshift); the other piece 107 aa | no / no / no |
| GCA_016699105.1 | Nanopore only | uL6 | 107 | broken gene (frameshift); the other piece 125 aa | yes / yes / yes |
| GCA_016699265.1 | Nanopore only | uL10 | 105 | broken gene (frameshift); the other piece 83 aa | no / no / no |
| GCA_047456305.1 | Illumina only | bL27 | 49 | broken gene (stop codon inside it); Skuld calls the other piece (51 aa) | no / no / no |
| GCA_963701245.1 | Nanopore only | bL21 | 49 | broken gene (frameshift); the other piece 61 aa | no / no / no |
| GCA_963716145.1 | Nanopore only | uL22 | 98 | broken gene (frameshift); the other piece 66 aa | yes / no / yes |
| GCA_963716145.1 | Nanopore only | uS10 | 68 | broken gene (frameshift); the other piece 51 aa | no / no / no |
| GCA_963698075.1 | Nanopore only | bL32 | 36 | detected only by KOfam | no / no / no |
| GCA_963705915.1 | Nanopore only | bL35 | 125 | detected only by KOfam | no / no / no |
| GCA_001029715.1 | Illumina only | bS21 | 85 | Pfam hit without a start that keeps 80% of it | no / no / no |
| GCA_010202645.1 | PacBio only | bL20 | 83 | Pfam hit without a start that keeps 80% of it | no / yes / no |
| GCA_963716145.1 | Nanopore only | uS3 | 83 | Pfam hit without a start that keeps 80% of it | no / no / no |
| GCA_963718575.1 | Nanopore only | bL35 | 80 | within reach of its evidence | no / yes / no |

The 184 genomes by the reads they were assembled from (NCBI).

| Assembled from | Genomes | Share of the detected genes | Genomes with a broken gene | Skuld’s missed genes |
| --- | ---: | ---: | ---: | ---: |
| Nanopore only | 64 | 35% | 4 | 11 |
| PacBio only | 51 | 28% | 0 | 1 |
| Illumina only | 49 | 27% | 1 | 2 |
| Long and short reads | 19 | 10% | 0 | 0 |
| Not stated | 1 | 1% | 0 | 0 |